\documentclass[11pt,letterpaper]{article}
\usepackage[T1]{fontenc}
\usepackage[utf8]{inputenc}
\usepackage[margin=1in,top=.95in,bottom=.95in,headheight=14pt,headsep=18pt,footskip=29pt]{geometry}
\usepackage{amsmath,amssymb,amsthm,mathtools}
\usepackage[sc]{mathpazo}
\usepackage{microtype,enumitem,fancyhdr,xcolor,tikz}
\usetikzlibrary{arrows.meta,calc,positioning}
\usepackage[font=small,labelfont=bf,labelsep=period]{caption}
\usepackage{algorithm,algpseudocode,booktabs,tabularx}
\definecolor{link}{rgb}{0.06,0.17,0.36}
\usepackage[colorlinks=true,linkcolor=link,citecolor=link,urlcolor=link,
 pdftitle={A Randomized Subexponential Algorithm for TSP with Arbitrary Real Weights},
 pdfauthor={Tony Y. Wu, Daniel Reichman, Nathaniel Itty}]{hyperref}
\usepackage[capitalize,nameinlink,noabbrev]{cleveref}
\setlist{topsep=4pt,itemsep=3pt,parsep=0pt,leftmargin=*}
\makeatletter
\renewcommand\paragraph{\@startsection{paragraph}{4}{\z@}%
  {1.65ex \@plus .5ex \@minus .25ex}{-1em}{\normalfont\normalsize\bfseries}}
\makeatother
\newtheorem{theorem}{Theorem}[section]
\newtheorem{lemma}[theorem]{Lemma}

\newtheorem*{mainrestated}{Theorem~\ref*{thm:main}}
\theoremstyle{definition}

\usepackage{float}
\algrenewcommand\algorithmicrequire{\textbf{Input}}
\algrenewcommand\algorithmicensure{\textbf{Output}}
\crefname{algorithm}{Algorithm}{Algorithms}
\crefname{appendix}{Appendix}{Appendices}
\Crefname{appendix}{Appendix}{Appendices}
\definecolor{light}{HTML}{F2F5F8}
\numberwithin{equation}{section}
\newcommand{\cC}{\mathcal C}
\newcommand{\cX}{\mathcal X}
\newcommand{\cA}{\mathcal A}
\newcommand{\bits}{\{0,1\}}
\newcommand{\F}{\mathbb F}
\newcommand{\Z}{\mathbb Z}
\newcommand{\E}{\mathbb E}
\newcommand{\poly}{\operatorname{poly}}
\newcommand{\sgn}{\operatorname{sgn}}

\newcommand{\floor}[1]{\lfloor #1\rfloor}
\newcommand{\ceil}[1]{\lceil #1\rceil}
\newcommand{\ind}[1]{\mathbf{1}\{#1\}}

\begin{document}
\thispagestyle{plain}
{\centering\Large\bfseries A Randomized Subexponential Algorithm for TSP\\ with Arbitrary Real Weights\par}
\smallskip
{\centering Tony Y. Wu \qquad Daniel Reichman \qquad Nathaniel Itty\par}
\medskip
\begingroup\small
\noindent\textbf{Abstract.}
Assuming the counting algorithm behind the recent refutation of the Exponential Time Hypothesis (ETH), we give a randomized $2^{o(n)}$-time algorithm for the asymmetric traveling salesman problem with arbitrary real edge costs. The algorithm reads one bit of every edge cost at a time and stores sums of tours, called pools. A single pool can cover exponentially many tours, and a short list of pools covers every tour that may still become optimal. After each bit, short random walks rebuild the pools. The algorithm decides feasibility exactly and finds an optimal tour with probability at least $2/3$. Its running time is $2^{O(n\log\log n/(\log n)^{1/8})}$. Concurrently and independently, Jabal Ameli, Mohrin, Nederlof and Wang obtained a subexponential algorithm for TSP with a similar core idea, in time $2^{O(n\log\log n/(\log n)^{1/36})}$; our list is rebuilt differently, by random walks.
\par\endgroup

\section{Introduction}\label{sec:intro}

In the asymmetric traveling salesman problem (ATSP), we are given a directed graph on $n$ vertices with a cost on every edge, and we seek a tour, a directed cycle through all vertices, of minimum total cost. Bellman~\cite{bellman} and Held and Karp~\cite{hk} solved ATSP in time $O(n^2 2^n)$. Stoian~\cite[Theorem~1]{stoian} reduces ATSP to min-plus products of $n\times n$ matrices, and with the min-plus algorithm of Liu~\cite[Theorem~1.1]{liu} this gives time $O(2^nn^{1.855})$. Apart from such polynomial savings, this bound has been beaten only on restricted inputs, such as integer costs in $\{0,\ldots,W\}$, in time $\poly(n,W)\,2^{n-\Omega(\sqrt{n/\log(nW)})}$~\cite{bjorklund}, and symmetric instances on bipartite graphs, assuming quadratic-time matrix multiplication~\cite{nederlof}, while Fan and Kang~\cite{fk} count directed Hamiltonian cycles, the case of zero costs, in time $2^{n-\Omega(n)}$. Under the Exponential Time Hypothesis (ETH), even deciding whether a tour exists requires $2^{\Omega(n)}$ time~\cite{ipz}. ETH has since been refuted by algorithms of OpenAI~\cite{oai} and Anthropic~\cite{anthropic} that count the satisfying assignments of bounded-width CNF formulas in subexponential time. At the core of OpenAI's algorithm is a fast contraction of Boolean tensor networks~\cite[Theorem~D.1]{oai}, which Gajulapalli~\cite{gj} isolates as a tool of its own. We state our result assuming this bound, in the special case and with the reduction from systems of local tests that Koana, Kumabe and Nederlof~\cite[Theorem~A.1 and Appendix~A]{kkn} use for Hamiltonicity, and we call it the ETH counting algorithm. Using these counting algorithms, Ajaykrishnan E S, Lokshtanov, Saurabh and Xue~\cite{after} and Koana, Kumabe and Nederlof~\cite{kkn} gave subexponential algorithms for directed Hamiltonicity, the unweighted counterpart of ATSP.

Long edge costs were the obstacle to subexponential ATSP. Known subexponential methods count tours with the costs written into the counted formula, so the formula grows with the bit length of the costs. They handle costs of $o(n)$ bits on sparse graphs~\cite{tulsyan}, but not costs of $n$ bits. We instead read the costs one bit at a time from the most significant bit, as in scaling algorithms. Each new bit doubles every tour cost and adds at most $n$, one for each edge of the tour, so a tour more than $n$ above the current minimum, the smallest tour cost on the bits read so far, stays more than $n$ above it and can never become optimal. The count then only has to handle costs within $n$ of the current minimum, so it works with small numbers. The difficulty is that exponentially many tours may still become optimal, and which ones depends on their costs on all bits read so far, long numbers that the count cannot test. Our main result is a subexponential algorithm for ATSP with arbitrary edge costs.

\begin{theorem}\label{thm:main}
Assume the ETH counting algorithm (\cref{thm:counting}). On simple $n$-vertex digraphs with arbitrary real edge costs, there is a randomized ATSP algorithm running in time $2^{O(n\log\log n/(\log n)^{1/8})}=2^{o(n)}$ with unit-cost exact additions and comparisons of reals. If the input consists of rational costs of total bit length $B$, the algorithm runs in $2^{O(n\log\log n/(\log n)^{1/8})}B^{O(1)}$ time. The algorithm decides feasibility exactly. On feasible inputs it always returns a tour, which is optimal with probability at least $2/3$.
\end{theorem}

Since the ETH counting algorithm follows from OpenAI's bound~\cite[Theorem~D.1]{oai} (\cref{app:counting}), \cref{thm:main} shows that ATSP in full generality, with arbitrary real edge costs, can be solved in $2^{o(n)}$ time, and so can symmetric TSP.

Concurrently and independently, Jabal Ameli, Mohrin, Nederlof and Wang~\cite{jmnw} solve TSP on directed graphs with integer weights in binary in time $O^*(2^{O(n\log\log n/(\log n)^{1/36})})$, building on the same ETH-refuting algorithms. The ideas are similar. Their algorithm also reads the weights one bit at a time from the most significant bit and represents the solutions close to the optimum by sums of solutions, and both works found their algorithms with ChatGPT Astra 6.3 (see the Use of AI section and~\cite[AI Disclosure]{jmnw}). They work with sparse Boolean constraint satisfaction problems with weighted variables, to which they reduce TSP, and they build their short lists by sampling and a covering argument from additive combinatorics, where we use random walks. \Cref{thm:main} improves the exponent $(\log n)^{1/36}$ to $(\log n)^{1/8}$.

The algorithm uses $2^{o(n)}$ space for real costs and $2^{o(n)}B^{O(1)}$ space for rational costs, whereas the deterministic Hamiltonicity algorithm of Koana, Kumabe and Nederlof~\cite[Theorem~1.2]{kkn} runs in polynomial space.

We handle the exponentially many tours that may still become optimal by grouping them into pools. A pool records a group of tours only through the multiplicity of each edge, that is, how many tours of the group use it. It covers every tour that belongs to some group of the same size with these multiplicities, so a pool covers many tours besides those it was formed from. If the group's total cost is close to its size times the current minimum, every tour the pool covers is close to the current minimum as well. Covering extra tours is then harmless, and the ETH counting algorithm can test exactly whether the pool covers a tour of a given cost. Our algorithm keeps a list of $2^{o(n)}$ pools that together cover every tour that may still become optimal.

Pools go stale as bits are read, because the gap between a group's total cost and its size times the current minimum grows, so we rebuild the list after every bit. The new list is built from scratch by $2^{o(n)}$ short random walks. Each step of a walk draws a new pool that covers one tour that may still become optimal, and a counting argument over the possible walks shows that every such tour lands in a pool of a given walk with probability at least $2^{-o(n)}$.

The rest adapts known tools. A variant of the weighted sparsification of~\cite{after}, which we construct in \cref{app:sparse}, reduces the input to sparse graphs. Signed counting of cycle covers~\cite{hm} together with the reduction of~\cite{kkn} from tests to tensor networks turns each pool test into a count for the ETH counting algorithm. Sampling by hashing~\cite{stock,vv}, with a hash that fits the counting algorithm (\cref{app:hash}), draws the new pools. \Cref{sec:overview} marks which parts are standard and where we differ from~\cite{jmnw}, and \cref{tab:prior} lists the earlier and concurrent bounds closest to ours.

\begin{table}[H]
\centering\fontsize{9.5}{11.1}\selectfont
\caption{Earlier and concurrent bounds closest to ours, under the cited assumptions, omitting polynomial factors.}\label{tab:prior}
\renewcommand{\arraystretch}{1.03}
\begin{tabularx}{\linewidth}{@{}>{\raggedright\arraybackslash}p{.31\linewidth}>{\raggedright\arraybackslash}X@{}}
\toprule
Work & Result \\
\midrule
Tulsyan~\cite[Theorem~1.5 and Section~11]{tulsyan} &
TSP on at most $Dn$ edges with costs in $\{0,\ldots,W\}$ in time $C2^{\delta n}(W+2)^C$, where $C$ depends on fixed $D,\delta>0$. Section~11 extends this to ATSP by splitting vertices.\\
\addlinespace[2pt]
Koana, Kumabe and Nederlof~\cite[Lemma~5.1 and the remark after it]{kkn} &
In $2^{O(n/\log n)}$ time, list graphs with $O(n\log^2 n)$ edges while retaining an optimum in at least one.\\
\addlinespace[2pt]
Ajaykrishnan E S et al.~\cite[Theorems~1.1 and~1.2]{after} &
Weighted sparsification and randomized directed Hamiltonicity in time $2^{O_\delta(n/(\log n)^{1/2-\delta})}$ for fixed $0<\delta<1/2$.\\
\addlinespace[2pt]
Fan and Kang~\cite{fk} &
Deterministic counting of directed Hamiltonian cycles in time $2^{n-\Omega(n)}$, without further assumptions.\\
\addlinespace[2pt]
Jabal Ameli, Mohrin, Nederlof and Wang~\cite[Theorem~1.2]{jmnw}, concurrent &
Randomized TSP on directed graphs with integer weights in binary in time $2^{O(n\log\log n/(\log n)^{1/36})}$. They also read the weights bit by bit and keep lists of sums of solutions, which they rebuild by sampling and a covering argument.\\
\bottomrule
\end{tabularx}
\end{table}

\begin{figure}[p]
\centering
\begingroup
\definecolor{mapnavy}{HTML}{182F48}
\definecolor{mapblue}{HTML}{144F84}
\definecolor{maploop}{HTML}{0E6A60}
\hypersetup{linkcolor=mapblue}
\newcommand{\maplink}[2]{\hyperref[#1]{\textbf{#2}}}
\begin{tikzpicture}[node distance=6.1mm and 10mm,
 box/.style={draw=mapnavy!60,rounded corners=2pt,align=left,text width=6.45cm,inner sep=5pt,font=\small,minimum height=1.63cm,text=mapnavy,line width=.55pt},
 key/.style={box,fill=mapblue!6,draw=mapblue,line width=.9pt},
 ar/.style={-{Stealth[length=5pt]},draw=mapnavy,thick}, lab/.style={font=\footnotesize\sffamily,fill=white,inner sep=1pt}]
\node[box,text width=9.8cm] (in) at (3.5,0) {
  \maplink{sec:costs}{1. Integer costs (\S\ref*{sec:costs})}\\[2pt]
  Replace the real edge costs by nonnegative $L$-bit integers that order the tours in the same way, ties included.};
\node[box,text width=9.8cm,below=of in] (sp) {
  \maplink{lem:sparsify}{2. Sparsify (Lemma~\ref*{lem:sparsify})}\\[2pt]
  List $2^{O(n\log q/q)}$ subgraphs with at most $128nq$ edges.
  If a tour exists, one subgraph keeps a minimum-cost tour.};
\node[box,text width=9.8cm,below=of sp] (bits) {
  \maplink{sec:prefix}{3. Read one bit of each cost (\S\ref*{sec:costs})}\\[2pt]
  Start with all costs zero and append one bit of every cost per round. A tour more than $n$ above the current minimum never becomes optimal.};
\node[box,text width=9.8cm,below=of bits] (pool) {
  \maplink{sec:pools}{4. The list between bits (\S\ref*{sec:pools})}\\[2pt]
  Keep a short list of pools, sums of at most $p$ tours whose average cost is close to the minimum, that together cover every tour that may still become optimal.};
\node[box,minimum height=2.12cm] (res) at ($(pool.south)+(-3.72,-1.86)$) {
  \maplink{lem:excess}{5. Excess bound (Lemma~\ref*{lem:excess})}\\[2pt]
  In every decomposition of such a pool, each tour costs at most $2^{p-1}n$ above the minimum, so a short residue fixes its cost.};
\node[box,minimum height=2.12cm] (eng) at ($(pool.south)+(3.72,-1.86)$) {
  \maplink{lem:query}{6. Feasibility queries (Lemma~\ref*{lem:query})}\\[2pt]
  Count tuples of tours with prescribed sums, residues, bits and hashes by the ETH counting algorithm.};
\node[box,text width=9.8cm] (one) at ($(pool.south)+(0,-4.67)$) {
  \maplink{lem:onebit}{7. Find the new minimum (Lemma~\ref*{lem:onebit})}\\[2pt]
  Query the old pools for the new minimum and for which of the tours they cover may still become optimal.};
\node[box,minimum height=2.1cm] (end) at ($(one.south)+(-3.72,-2.04)$) {
  \maplink{sec:finish}{8. Finish (\S\ref*{sec:finish})}\\[2pt]
  After the last bit, recover an optimal tour. Return the cheapest verified tour over all subgraphs.};
\node[key,minimum height=2.1cm] (rp) at ($(one.south)+(3.72,-2.04)$) {
  \maplink{lem:rebuild}{9. Rebuild by random walks (Lemma~\ref*{lem:rebuild})}\\[2pt]
  Run $2^{o(n)}$ random walks of $p$ steps. Each step draws a new pool that covers a tour that may still become optimal.};
\draw[ar] (in)--(sp);
\draw[ar] (sp)--node[lab]{For each subgraph with a tour}(bits);
\draw[ar] (bits)--(pool);
\draw[ar] (pool.south)--++(0,-0.34)-|(res.north);
\draw[ar] (pool.south)--++(0,-0.34)-|(eng.north);
\draw[ar] (res.south)|-($(one.north)+(-1.1,0.4)$)--($(one.north)+(-1.1,0)$);
\draw[ar] (eng.south)|-($(one.north)+(1.1,0.4)$)--($(one.north)+(1.1,0)$);
\draw[ar] (one.south)--++(0,-0.32)-|node[lab,pos=0.75,left]{Last bit}(end.north);
\draw[ar] (one.south)--++(0,-0.32)-|node[lab,pos=0.75,right]{More bits}(rp.north);
\draw[ar,draw=maploop] (rp.east)--++(0.51,0) |-node[lab,rotate=90,pos=.25,text=maploop]{Next bit}(pool.east);
\end{tikzpicture}
\endgroup
\caption{Roadmap of the algorithm. Here $L$ is the number of bits of the integer costs, $p=q^2$ is the largest pool size and $q=\floor{(\log n)^{1/8}}$. Steps 3 to 7 and 9 repeat once per bit. The shaded step is the main difference from the concurrent work of Jabal Ameli, Mohrin, Nederlof and Wang~\cite{jmnw}.}
\label{fig:roadmap}
\end{figure}
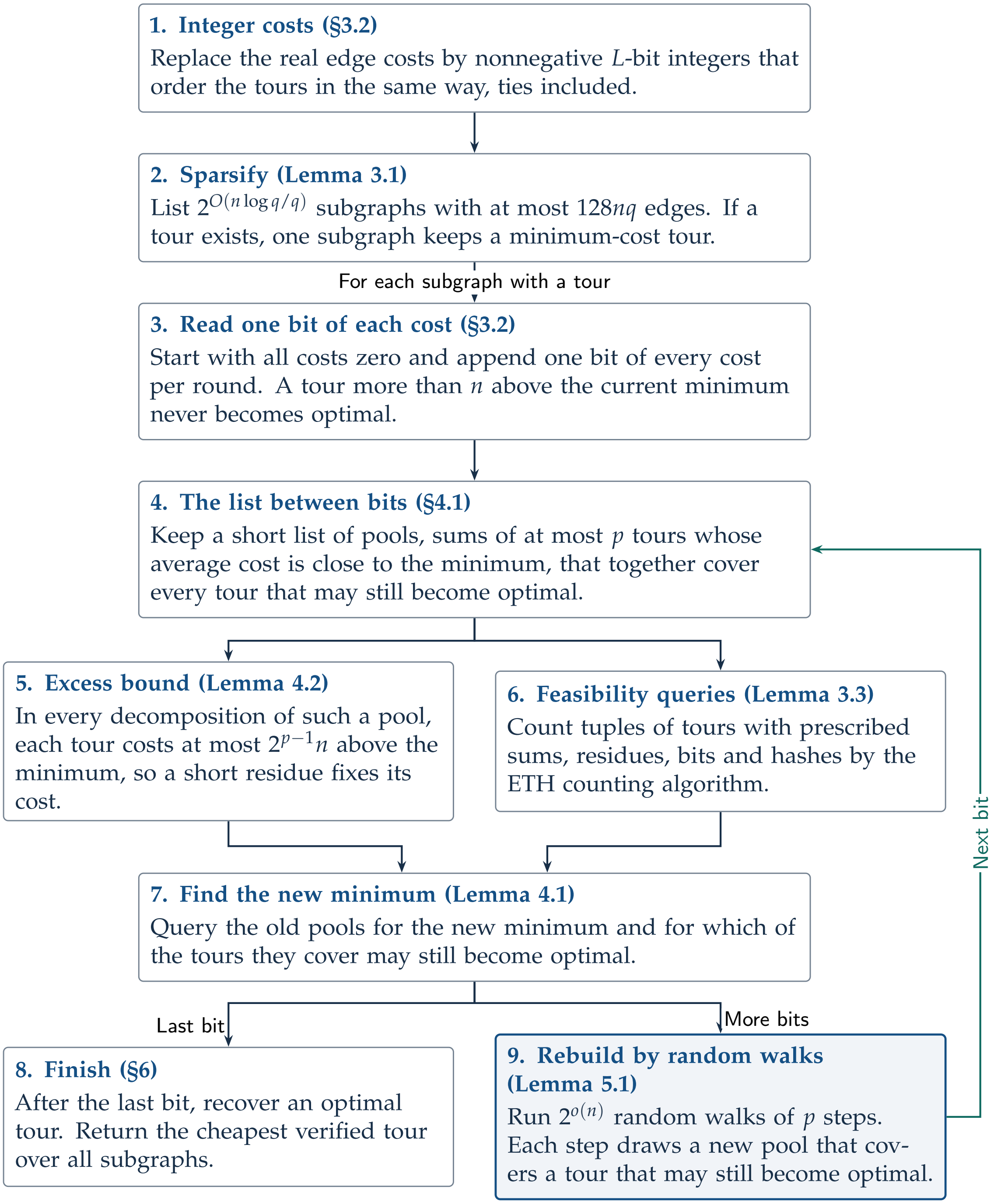

\Cref{sec:overview} gives a technical overview of the algorithm. \Cref{sec:prelim} collects preliminaries, \cref{sec:bit,sec:walk} handle one bit, and \cref{sec:finish} proves \cref{thm:main}. \Cref{sec:bit,sec:walk,sec:finish} each state their main result, outline its proof, and then give the details. \Cref{fig:roadmap} is a roadmap of the algorithm, with links to the statements and proofs.

\section{Technical overview}\label{sec:overview}

The algorithm reads the edge costs one bit at a time and keeps a list of $2^{o(n)}$ pools, sums of a few tours, that together cover every tour that may still become optimal (\cref{sec:ov-bits,sec:ov-pools}). After each bit it finds the new minimum by querying the pools (\cref{sec:ov-onebit}) and rebuilds the list from scratch by short random walks (\cref{sec:ov-walk}). Every query is answered by counting tuples of tours with the ETH counting algorithm (\cref{thm:counting}), which our result assumes (\cref{sec:ov-query}). \Cref{fig:roadmap} shows these steps.

Reading the costs bit by bit, pools and their cost test are shared with the concurrent work~\cite{jmnw}. We differ from it in rebuilding the list by random walks and in working with tours directly. The other steps adapt known tools, which we cite where they are used.

\subsection{Reading the costs one bit at a time}\label{sec:ov-bits}

The input costs are arbitrary reals. After the reduction of \cref{sec:costs}, which keeps the order of the tours, the edge costs are nonnegative integers, all written in binary with the same number $L$ of bits, where $L$ is polynomial in $n$ for real costs and in $B$ for rational costs. We read the bits of all costs together, from the most significant bit to the least significant, as in scaling algorithms. After $\ell$ bits, the prefix cost of an edge is the integer formed by the first $\ell$ bits of its cost. For instance, an edge of cost $13=(1101)_2$ has prefix costs $0,1,3,6,13$. Write $c$ for the current prefix costs and $\beta\in\bits^m$ for the vector of next bits, where $m$ is the number of edges, so that the next prefix costs are $c'=2c+\beta$.

Fix a graph that contains a tour; \cref{sec:ov-params} explains which graphs we use. Let $c(x)$ be the cost of a tour $x$, and let $\mu$ and $\mu'$ be the minimum costs of a tour under $c$ and $c'$, that is, before and after the next bit is read. A tour has $n$ edges, so
\[
  2c(x)\le c'(x)\le 2c(x)+n,\qquad 2\mu\le\mu'\le 2\mu+n .
\]
Hence $c(x)>\mu+n$ implies $c'(x)>\mu'+n$. We call a tour active if $c(x)\le\mu+n$. A tour that is not active stays inactive after every later bit, so an optimal tour is active after every bit.

The algorithm thus only has to follow the active tours from one bit to the next, but listing them is too expensive. If all edge costs agree in their first $\ell$ bits, all tours have the same prefix cost after $\ell$ bits, and all $(n-1)!$ tours of the complete digraph are active. Counting could handle exponentially many tours, but whether a tour is active depends on its prefix cost, a number with up to $L$ bits. A count that adds up such costs has to store many $L$-bit partial sums, more bits than the counting algorithm allows once $L\ge n$.

\subsection{Pools and an exact cost test}\label{sec:ov-pools}

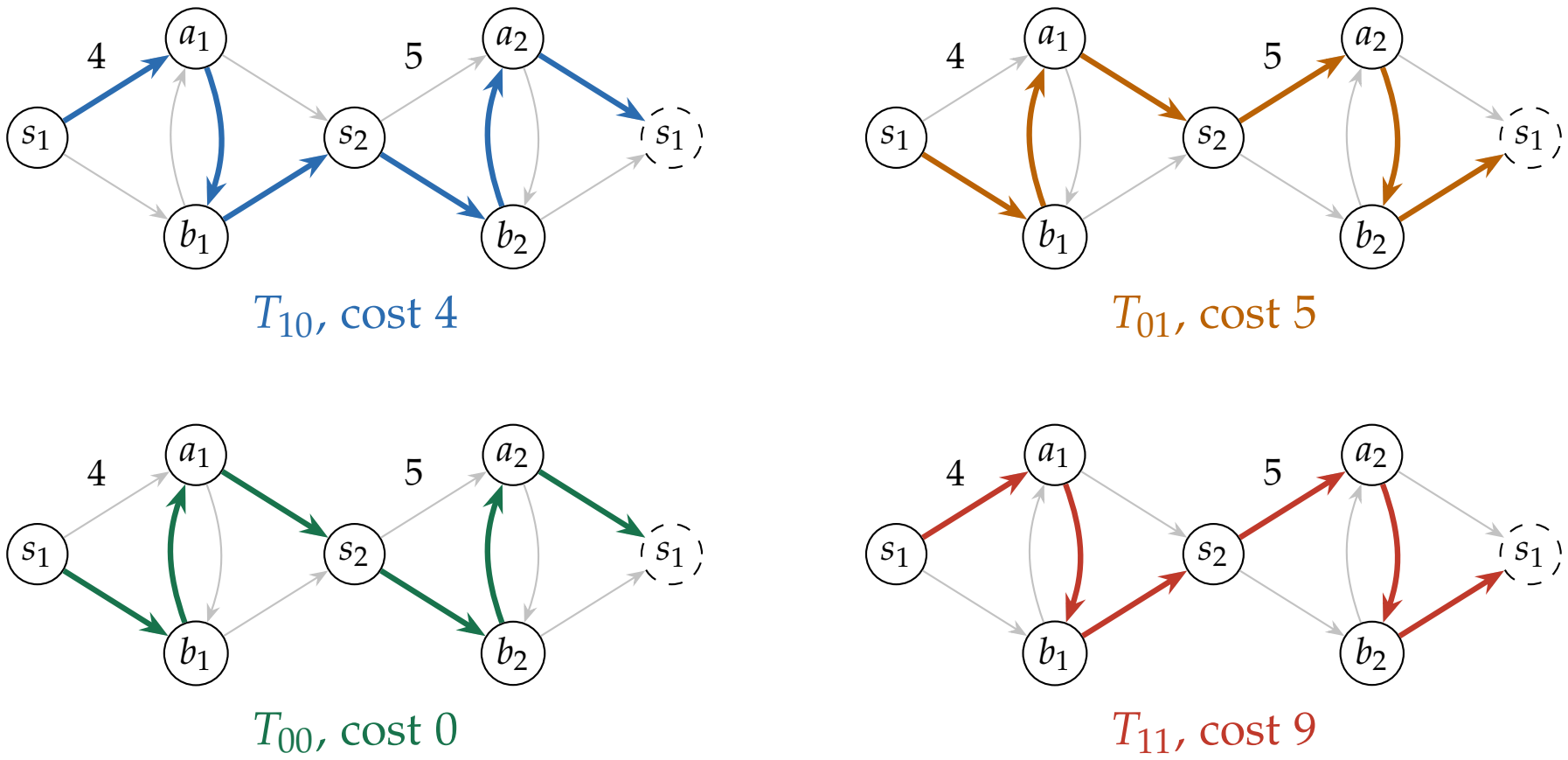
\begin{figure}[H]
\centering
\begingroup
\definecolor{cA}{HTML}{18734C}\definecolor{cB}{HTML}{C0392B}
\definecolor{cC}{HTML}{2B6CB0}\definecolor{cD}{HTML}{BA6205}
\tikzset{v/.style={circle,draw,inner sep=1.2pt,minimum size=13pt,font=\scriptsize,fill=white},
 g/.style={gray!48,-{Stealth[length=4pt]}},
 t/.style={very thick,-{Stealth[length=6pt]}}}
\newcommand{\base}{
 \node[v] (s1) at (0,0) {$s_1$};
 \node[v] (a1) at (1.2,0.75) {$a_1$}; \node[v] (b1) at (1.2,-0.75) {$b_1$};
 \node[v] (s2) at (2.4,0) {$s_2$};
 \node[v] (a2) at (3.6,0.75) {$a_2$}; \node[v] (b2) at (3.6,-0.75) {$b_2$};
 \node[v,dashed] (s1b) at (4.8,0) {$s_1$};
 \foreach \x/\y in {s1/a1,s1/b1,a1/s2,b1/s2,s2/a2,s2/b2,a2/s1b,b2/s1b}{\draw[g] (\x)--(\y);}
 \draw[g] (a1) to[bend left=20] (b1); \draw[g] (b1) to[bend left=20] (a1);
 \draw[g] (a2) to[bend left=20] (b2); \draw[g] (b2) to[bend left=20] (a2);
 \node[font=\scriptsize] at (0.45,0.62) {4}; \node[font=\scriptsize] at (2.85,0.62) {5};}
\newcommand{\stageone}[2]{\ifnum#1=1 \draw[t,#2] (s1)--(a1); \draw[t,#2] (a1) to[bend left=20] (b1); \draw[t,#2] (b1)--(s2);
 \else \draw[t,#2] (s1)--(b1); \draw[t,#2] (b1) to[bend left=20] (a1); \draw[t,#2] (a1)--(s2); \fi}
\newcommand{\stagetwo}[2]{\ifnum#1=1 \draw[t,#2] (s2)--(a2); \draw[t,#2] (a2) to[bend left=20] (b2); \draw[t,#2] (b2)--(s1b);
 \else \draw[t,#2] (s2)--(b2); \draw[t,#2] (b2) to[bend left=20] (a2); \draw[t,#2] (a2)--(s1b); \fi}
\newcommand{\panel}[6]{\begin{scope}[shift={(#1)}]\base\stageone{#2}{#4}\stagetwo{#3}{#4}
 \node[font=\small,#4] at (2.4,-1.35) {#5, cost #6};\end{scope}}
\begin{tikzpicture}
\panel{0,0}{1}{0}{cC}{$T_{10}$}{4}
\panel{6.5,0}{0}{1}{cD}{$T_{01}$}{5}
\panel{0,-3.15}{0}{0}{cA}{$T_{00}$}{0}
\panel{6.5,-3.15}{1}{1}{cB}{$T_{11}$}{9}
\end{tikzpicture}
\endgroup
\caption{Two decompositions of the same pool. The two tours in each row together use every edge exactly once. The dashed $s_1$ is the starting vertex drawn a second time. At stage $i$, a subscript bit of one means that $a_i$ is visited before $b_i$. Only $s_1\to a_1$ and $s_2\to a_2$ have nonzero costs, 4 and 5.}
\label{fig:pool}
\end{figure}

We store sums of tours instead of tours. Identify a tour with its incidence vector in $\bits^m$. A pool of size $t$ is a vector $M=x_1+\cdots+x_t$ for tours $x_1,\ldots,x_t$, possibly repeated, where $t\le p$ for a parameter $p$ that grows slowly with $n$. We store only the $m$ edge multiplicities of $M$, and the size is determined by $M$ since every tour has $n$ edges. A pool covers a tour $x$ if some decomposition of $M$ into $t$ tours contains $x$, so it can cover tours that were not used to form it. In \cref{fig:pool}, the tours of costs 4 and 5 give the same pool as the tours of costs 0 and 9,
\[
  T_{10}+T_{01}=T_{00}+T_{11}.
\]
Chaining $n/3$ stages as in \cref{fig:pool} shows that a single pool of two tours can cover $2^{n/3}$ tours.

The point of a pool is an exact cost test. The excess of a tour $x$ is $c(x)-\mu$, its cost above the current minimum, and the excess of a sum $U$ of $t$ tours is $c(U)-t\mu$. In every decomposition $U=x_1+\cdots+x_t$, the excesses of the tours are nonnegative and add up to the excess of $U$. If $U$ has excess at most $\xi$, every tour it covers therefore costs between $\mu$ and $\mu+\xi$, and its cost is determined by its residue modulo $\xi+1$. The ETH counting algorithm can test such a residue (\cref{lem:query}). For a pool of excess at most $\xi$ and each $0\le\theta\le\xi$, one query thus decides whether the pool covers a tour of cost $\mu+\theta$. In \cref{fig:pool}, where $n=6$ and $\mu=0$, the pool $T_{10}+T_{01}$ has excess 9, and asking for residue zero modulo 10 finds the optimum $T_{00}$, a tour that was not used to form the pool.

We call a pool admissible if its excess is at most $2^{p-1}n$, a bound explained in \cref{sec:ov-walk}. This bound has $p+\log n$ bits, which is $O(\log n)$ for the choice of $p$ in \cref{sec:ov-params}, so the residues stay short. A list of pools is valid if all its pools are admissible and every active tour is covered by one of them. The algorithm keeps a valid list for the current prefix costs.

\subsection{Reading one more bit}\label{sec:ov-onebit}

Suppose we hold a valid list for $c$ and read the next bit. Every tour that is active for $c'$ was active for $c$, so the old list still covers it. A tour $x$ covered by an admissible old pool satisfies
\[
  0\le c'(x)-2\mu=2\bigl(c(x)-\mu\bigr)+\beta(x)\le 2^pn+n,
\]
where $\beta(x)$ is the number of edges of $x$ whose next bit is one. Residues modulo $Q=(2^p+1)n+1$ are therefore exact for these tours. Write $\mu'=2\mu+\delta$ with $0\le\delta\le n$. A new minimizer is covered by some old pool and can be placed first in a decomposition, so $\delta$ is the least $\theta\in\{0,\ldots,n\}$ for which some old pool has a decomposition whose first tour $x$ satisfies $c'(x)-2\mu\equiv\theta\pmod Q$. Once $\delta$ is known, a covered tour is active for $c'$ exactly when $c'(x)-2\mu$ lies in $[\delta,\delta+n]$, so the old list also decides which of the tours it covers remain active. After the last bit we recover an optimal tour from a pool attaining $\delta$ by fixing the tour's edge bits one at a time (\cref{lem:onebit}).

The old list need not be valid for $c'$, because its pools need not stay admissible. The excess of a pool of size $t$ under $c'$ is at most twice its excess under $c$ plus $tn$, so the excess can double at every bit. Since the modulus of the cost test must exceed the excess, it would double as well, and over many bits the residues would grow too long to encode for the ETH counting algorithm. We therefore build a new valid list of pools after every bit.

\subsection{Rebuilding the list by random walks}\label{sec:ov-walk}

Let $A$ be the set of tours active for $c'$, we must cover $A$. We build these pools by short random walks. Step $i$ of a walk forms a new pool by adding a tour of $A$ to a sum of $i$ tours that the walk allows, and draws one such pool nearly uniformly. To decide which sums are allowed, a walk keeps a state $V_i\in\Z^m$, the sum of the pools drawn before step $i$, starting from $V_0=0$. These pools have sizes $1,\ldots,i$, so $V_i$ is a sum of $\tau_i=i(i+1)/2$ tours. For a vector $V$ let
\begin{align*}
  B_i(V)&=\bigl\{x_1+\cdots+x_i:\ x_1,\ldots,x_i\text{ are tours with }x_1+2x_2+\cdots+ix_i=V\bigr\},\\
  D_i(V)&=\bigl\{x+U:\ x\in A,\ U\in B_i(V)\bigr\}.
\end{align*}
Both are sets of distinct vectors in $\Z^m$. At step $i$, the allowed sums are the elements of $B_i(V_i)$, and $D_i(V_i)$ holds the pools the step can form. Every allowed sum plus a fixed tour of $A$ is a pool the step can form, so the drawn pool covers that tour with fair probability unless the pools far outnumber the allowed sums. Averaged over the randomness of the walk, this cannot happen at every step, since each drawn pool becomes an allowed sum at the next step and there are only $2^{O(m\log p)}$ states and sums of at most $p$ tours. At steps $i=0,\ldots,p-1$ the walk draws $Y_i$ from $D_i(V_i)$, nearly uniformly over its distinct vectors, saves $Y_i$ as a pool of size $i+1$, and sets $V_{i+1}=V_i+Y_i$. We call the sequence $Y_0,\ldots,Y_{p-1}$ a run of the walk. The weights $1,\ldots,i$ in the definition of $B_i$ make every saved pool an allowed sum at the next step. Indeed, if $Y_i=x+x_1+\cdots+x_i$ with $\sum_j jx_j=V_i$, then $V_{i+1}=x+\sum_j(j+1)x_j$, so the tuple $(x,x_1,\ldots,x_i)$ shows that
\begin{equation}\label{eq:ov-step}
  Y_i\in B_{i+1}(V_{i+1}).
\end{equation}

Fix an active tour $z$. At step $i$, the vectors $z+U$ with $U\in B_i(V_i)$ are $|B_i(V_i)|$ distinct elements of $D_i(V_i)$, and each covers $z$. With an exactly uniform draw, $Y_i$ therefore covers $z$ with probability at least $|B_i(V_i)|/|D_i(V_i)|$. It remains to show that this ratio is not small at a random step of a random run, and for this we bound the expectation of $\prod_{i=0}^{p-1}|D_i(V_i)|/|B_i(V_i)|$ over a run. We compare the walk with a backward process. It starts from a vector $V_p$ and, for $i=p,\ldots,1$, subtracts a uniform element of $B_i(V_i)$ from the current vector $V_i$ to obtain $V_{i-1}$. By \eqref{eq:ov-step}, every run read in reverse is a possible outcome of the backward process started from its final state, with probability $\prod_{i=1}^{p}|B_i(V_i)|^{-1}$, so these probabilities add up to at most one over the runs ending in the same state. A run has probability $\prod_{i=0}^{p-1}|D_i(V_i)|^{-1}$. Since $|B_0(V_0)|=1$, the product of the $1/|B_i(V_i)|$ over $i<p$ is $|B_p(V_p)|$ times the backward probability of the run, so
\[
 \E\prod_{i=0}^{p-1}\frac{|D_i(V_i)|}{|B_i(V_i)|}
 =\sum_{\text{runs}}\ \prod_{i=0}^{p-1}\frac{1}{|B_i(V_i)|}
 \le\sum_{V_p}|B_p(V_p)|\le N ,
\]
where $N=((\tau_p+1)(p+1))^m$ bounds the number of final states times the number of sums of $p$ tours. So over the $p$ steps the ratios $|D_i(V_i)|/|B_i(V_i)|$ multiply to at most $N$ on average, so at a uniformly random step of a random run the ratio $|B_i(V_i)|/|D_i(V_i)|$ is at least $N^{-1/p}$ on average. The arithmetic--geometric mean inequality and convexity make this precise. The pool drawn at a uniformly random step covers $z$ with probability at least $N^{-1/p}=2^{-O(m\log p/p)}$ (\cref{lem:cover}).

The algorithm cannot draw exactly uniformly, and drawing a uniform decomposition instead would favor vectors with many decompositions. We hash the vectors themselves and fix their bits one at a time, following Stockmeyer~\cite{stock} and Valiant and Vazirani~\cite{vv}. This returns each vector of $D_i(V_i)$ with probability at least $1/(8|D_i(V_i)|)$, however many decompositions it has (\cref{lem:draw}). Each run of the walk therefore keeps at least an $8^{-p}$ fraction of its probability under uniform draws, and so does the coverage bound. Running $8^p\,2^{O(m\log p/p)}(m+\log L)$ walks and keeping all their pools covers every active tour, except with probability at most $1/(3L)$, by a union bound over at most $2^m$ tours.

The saved pools are admissible, with excesses now taken for $c'$. The tours $x_1,\ldots,x_i$ of an allowed sum need not be active, but their excesses are nonnegative, so the excess of $x_1+\cdots+x_i$ is at most the excess $c'(V_i)-\tau_i\mu'$ of the state. The excess of $Y_i$ is therefore at most $n$ plus the excess of $V_i$, and the excess of $V_{i+1}$ is at most twice that of $V_i$ plus $n$. Starting from zero, $Y_i$ has excess at most $2^in\le2^{p-1}n$, which is the bound in the definition of admissible pools.

A draw only asks whether $D_i(V_i)$ contains a vector with some prescribed bits and hash value. For each old pool, one query asks for tours $y_1,\ldots,y_t$ that decompose the pool, with $y_1$ active for $c'$ by the residue test of \cref{sec:ov-onebit}, and tours $x_1,\ldots,x_i$ with $\sum_j jx_j=V_i$, such that $y_1+x_1+\cdots+x_i$ has the prescribed bits and hash value. Every active tour is covered by an old pool and can be placed first in a decomposition, so some query succeeds exactly when $D_i(V_i)$ contains such a vector. A query involves at most $2p-1$ tours. The first list, before any bit is read, is built in the same way, with every tour active and no old list.

\subsection{Answering queries with the ETH counting algorithm}\label{sec:ov-query}

The ETH counting algorithm (\cref{thm:counting}) counts the satisfying assignments of a system of local Boolean tests on $s$ bits in time $2^{O(s/\sqrt{\log s})}$. We use it for two things. The first is to check whether some pool of the list has a decomposition with prescribed properties, such as a first tour whose cost residue lies in a given range. This finds the new minimum and decides which covered tours stay active (\cref{lem:onebit}). The second is to sample a new pool from $D_i(V_i)$ so that every pool in it is drawn with probability at least $1/(8|D_i(V_i)|)$. We do this by hashing, and each step of the sampler is again a check of this kind (\cref{lem:membership,lem:draw}). Both uses ask whether some tuple of at most $2p-1$ tours satisfies a few conditions, which we call a feasibility query. \Cref{lem:query} answers each query with two counts, whose difference is the signed count of Hajiaghayi and Mittal~\cite{hm}, in which cycle covers with more than one cycle cancel (\cref{app:tour}). On a graph with $m$ edges a query has $O(pm)$ bits and takes time $2^{O(pm/\sqrt{\log n})}$.

\subsection{Sparse graphs and the parameters}\label{sec:ov-params}

The ETH counting algorithm answers our queries in time $2^{o(n)}$ only on sparse graphs, since a query on a graph with $m$ edges takes time $2^{O(pm/\sqrt{\log n})}$ (\cref{sec:ov-query}). We make the graph sparse with a variant of the weighted sparsification of~\cite{after}. For a parameter $q$, a fast construction that~\cite[Section~5]{after} outlines and \cref{app:sparse} carries out lists $2^{O(n\log q/q)}$ spanning subgraphs with at most $128nq$ edges and all degrees at most $64q^2$, one of which contains a minimum-cost tour of the input whenever a tour exists (\cref{lem:sparsify}). We run the bit-by-bit algorithm on each listed subgraph that has a tour, verify the tour it returns, and return the cheapest verified tour. Only the subgraph containing an optimal tour needs to succeed, so the error probability does not grow with the number of subgraphs.

In total, for each of the $2^{O(n\log q/q)}$ sparse subgraphs, the algorithm reads the $L$ bits of the costs one at a time and keeps a list of pools that covers every active tour. After each bit it queries the pools for the new minimum and then rebuilds the list by random walks, each draw of which makes $O(m\log p)$ queries per old pool. The running time is therefore the product of the number of subgraphs, the square of the list length, the time of one query and a polynomial in $n$ and $L$. Larger pools shorten the list and lengthen the queries. With $m=O(nq)$, a list has $2^{O(nq\log p/p)}$ pools and a query takes time $2^{O(pnq/\sqrt{\log n})}$. Setting $p=q^2$ makes these $2^{O(n\log q/q)}$ and $2^{O(nq^3/\sqrt{\log n})}$, and $q=\floor{(\log n)^{1/8}}$, for which $q^4\le\sqrt{\log n}$, bounds both by $2^{O(n\log\log n/(\log n)^{1/8})}$, the rate of \cref{thm:main}. Storing the list takes $2^{o(n)}\poly(\log L)$ space.

\section{Preliminaries}\label{sec:prelim}

\subsection{Notation}\label{sec:notation}

All graphs are finite and directed and have neither loops nor parallel edges, though they may contain both $u\to v$ and $v\to u$. For an edge $u\to v$, the vertex $u$ is its tail and $v$ its head. The input graph has vertex set $[n]=\{1,\ldots,n\}$ with $n\ge3$. A tour is a directed Hamiltonian cycle. A cycle cover is a set of edges in which every vertex is the tail of exactly one edge and the head of exactly one edge, so the tours are the cycle covers that consist of a single cycle.

For a graph $H$ with $m$ edges in a fixed order, we identify a set of edges with its incidence vector in $\bits^m$ and write $F$ for the set of tours of $H$. For an integer $t\ge0$, let
\[
  tF=\{x_1+\cdots+x_t:\ x_1,\ldots,x_t\in F\},
\]
where the tours may repeat and $0F=\{0\}$. A decomposition of $U\in tF$ is a tuple of tours $x_1,\ldots,x_t$ with $U=x_1+\cdots+x_t$. For $t\ge1$, the vector $U$ covers $x\in F$ if some decomposition of $U$ contains $x$, that is, if
\[
  U-x\in(t-1)F.
\] A cost vector $c\in\Z^m$ is extended linearly,
\[
  c(U)=\sum_ec_eU_e\qquad\text{for }U\in\Z^m.
\]
For integers $z$ and $d\ge1$, $z\bmod d$ is the least nonnegative residue of $z$ modulo $d$. All logarithms are to base two.

\subsection{From real costs to integer prefix costs}\label{sec:costs}

Only the order of the tour costs matters, ties included, so we replace the input costs by integers that induce the same order.

For undirected TSP we replace each edge by two opposite edges of the same cost. We discard loops and keep a cheapest edge for each ordered pair of vertices. Edges may be missing and costs may be negative. Let $m_0$ be the number of remaining edges. If $m_0<n$, there is no tour.

For real costs $w\in\mathbb R^{m_0}$, counting each exact addition or comparison of reals as one operation, the weight reduction of Frank and Tardos~\cite{ft}, in the form of Fischer, Polak and Schmidt~\cite[Theorem~1.4]{fps}, which performs only additions and comparisons of reals~\cite[Section~3.1]{fps}, computes in time polynomial in $m_0$ integers $v_e$ with $O(m_0^3)$ bits each such that any two tours compare in the same way under $v$ as under $w$, ties included.\footnote{Precisely, $w^\top z\ge0$ if and only if $v^\top z\ge0$ for every $z\in\{-1,0,1\}^{m_0}$. Apply this to $x-y$ and $y-x$ for tours $x$ and $y$.} For rational costs of total bit length $B$ we instead multiply all costs by the product of their denominators, which gives integers $v_e$ with $O(B)$ bits. In both cases put
\[
  W_e=v_e-\min_fv_f.
\]
Every tour has $n$ edges, so this shift preserves the order of tours, and now $W_e\ge0$.

\phantomsection\label{sec:prefix}Write the $W_e$ in binary with a common length $L\ge1$. For $0\le\ell\le L$, the prefix cost of an edge $e$ after $\ell$ bits is
\[
   c^{(\ell)}_e=\floor{W_e/2^{L-\ell}},
\]
the integer formed by the first $\ell$ bits of $W_e$. Thus $c^{(0)}=0$, $c^{(L)}=W$, and
\[
  c^{(\ell+1)}=2c^{(\ell)}+\beta,
\]
where $\beta\in\bits^{m_0}$ holds the $(\ell+1)$-st bits of the costs. Let $B_{\rm int}$ be the encoding length of the graph with costs $W$. Both $L$ and $B_{\rm int}$ are polynomial in $n$ for real inputs and polynomial in $B$ for rational inputs.

\subsection{Sparsification}\label{sec:sparse}

The counting algorithm of \cref{sec:counting} needs few variables, and each of its tests may read only a few of them, so we pass to sparse graphs with low degrees. Ajaykrishnan E S et al.~\cite[Theorem~1.2]{after} list spanning subgraphs of outdegree $O(q^2)$, one of which keeps a minimum-cost tour, in time $n^{O(n/q)}$, which is too large to give subexponential time for the $q$ we use. Their Section~5 outlines a faster construction based on representative families. For completeness, we give such a construction in \cref{app:sparse}. It also bounds the number of edges and the indegrees, and gives the following lemma.

\begin{lemma}[Weighted sparsification]\label[lemma]{lem:sparsify}
Let $G$ be a graph on $n$ vertices with integer edge costs and encoding length $B_{\rm int}$, and let $3\le q\le n$ be an integer. In time $2^{O(n\log q/q)}(n+B_{\rm int})^{O(1)}$ we can list at most $(128q^2)^{\ceil{n/q}}=2^{O(n\log q/q)}$ spanning subgraphs of $G$, each with at most $128nq$ edges and with all indegrees and outdegrees at most $64q^2$. If $G$ has a tour, at least one listed subgraph contains a minimum-cost tour of $G$.
\end{lemma}

\subsection{Counting with the ETH algorithm}\label{sec:counting}\label{sec:interface}

The ETH counting algorithm lets us decide whether tuples of tours of a sparse graph with prescribed properties exist. A Boolean test is a constraint on some of the variables of a system of Boolean variables. Its arity is the number of variables it reads, and the number of occurrences of a system is the sum of the arities of its tests.

\begin{theorem}[ETH counting algorithm]\label{thm:counting}
Fix a constant $C\ge1$. Consider a system of Boolean tests with at most $Cs$ variables and at most $Cs$ occurrences, where $s\ge2$, in which every test reads at most $\ceil{s^{9/10}}$ variables and can be evaluated in time polynomial in $s+B_{\rm desc}$, where $B_{\rm desc}$ is the length of the description of the system. The number of satisfying assignments can be computed deterministically in time $2^{O(s/\sqrt{\log s})}(s+B_{\rm desc})^{O(1)}$.
\end{theorem}

This is OpenAI's bound~\cite[Theorem~D.1]{oai} in the form stated by Koana, Kumabe and Nederlof~\cite[Theorem~A.1]{kkn}, combined with their reduction from systems of tests to tensor networks~\cite[Appendix~A]{kkn}. \Cref{app:counting} recalls the reduction. We use \cref{thm:counting} only through \cref{lem:query} below.

Fix a graph $H$ with $m\ge n$ edges listed by \cref{lem:sparsify} for some $q$, and an integer $p\ge1$. A tour variable $x_a$ is the edge indicator vector of a tour of $H$, with bit $x_{a,e}$ at edge $e$. One of them takes $m$ bits, so $r$ of them take $rm$ bits. Two tour variables may take the same tour. A feasibility query asks whether tour variables $x_1,\ldots,x_r$ exist that satisfy a combination of the conditions below. Let
\[
  \gamma=\ceil{\log(p+1)},\qquad \lambda=m\gamma,\qquad Q=(2^p+1)n+1.
\]

\begin{center}
\setlength{\fboxsep}{9pt}
\colorbox{light}{\begin{minipage}{\dimexpr\linewidth-2\fboxsep\relax}
{\bfseries Feasibility query.} Any of the following conditions may be imposed together.
\begin{enumerate}[label=\textup{(\alph*)},leftmargin=1.75em,topsep=4pt,itemsep=4pt]
\item Fix some bits $x_{a,e}$ of individual tour variables.
\item Require $\sum_a\alpha_ax_a=V$ coordinatewise, for coefficient vectors $\alpha\in\{0,\ldots,p\}^r$ and target vectors $V\in\Z^m$, where no tour variable has a nonzero coefficient in two of them.
\item For one tour variable $x_a$, an integer vector $\omega\in\Z^m$, an integer $z_0$ and an interval $I\subseteq\{0,\ldots,Q-1\}$, require $(\omega^\top x_a+z_0)\bmod Q\in I$. Only $\omega$ and $z_0$ modulo $Q$ enter the query.
\item For a set $S$ of at most $p$ tour variables, let the aggregate be $U=\sum_{a\in S}x_a$. Write each coordinate of $U$ in $\gamma$ bits and concatenate them in edge order into a string of $\lambda$ bits. We can fix some bits of this string and optionally require $h(U)=0^u$ for a hash $h$ from \cref{lem:hash} with $0\le u\le\lambda+2$.
\end{enumerate}
\end{minipage}}
\end{center}

\begin{lemma}[Feasibility queries]\label[lemma]{lem:query}
Assume \cref{thm:counting}. Suppose that $p\le\log n$ and that $q$ and $r$ are at most a fixed power of $\log n$. Put $s_0=rm+m\log(p+1)$. A feasibility query can be decided in time $2^{O(s_0/\sqrt{\log n})}(n+B_{\rm int})^{O(1)}$. If the answer is positive, a satisfying tuple can be recovered with $O(rm)$ further queries that fix one bit at a time.
\end{lemma}

The first term of $s_0$ pays for one bit per edge per tour variable, and the second for the binary digits of one sum of tour variables. \Cref{app:tour} proves the lemma by writing the conditions as Boolean tests with $O(s_0)$ occurrences.

\section{Reading one bit}\label{sec:bit}

This section proves \cref{lem:onebit}. Given a list of pools that is valid for the prefix costs $c$, feasibility queries find the minimum tour cost for the next prefix costs $c'$, recover a tour attaining it, and decide which of the covered tours stay active for $c'$. We state the lemma after defining pools and valid lists, and prove it with the excess bound of \cref{lem:excess}, which makes the residues in these queries exact.

\subsection{Pools and valid lists}\label{sec:pools}

Fix a graph $H$ with $m\ge n$ edges listed by \cref{lem:sparsify} whose set $F$ of tours is nonempty, a prefix cost $c\in\Z_{\ge0}^m$ on its edges as in \cref{sec:costs}, and an integer $p\ge1$. Let $\mu=\min_{x\in F}c(x)$, and let
\[
   \cA(c)=\{x\in F:\ c(x)\le\mu+n\}
\]
be the set of tours active for $c$. The next bit doubles every tour cost and adds at most $n$, so a tour that is not active stays inactive, $\cA(c')\subseteq\cA(c)$ (\cref{lem:onebit}(i)). A minimum tour for the full costs is therefore active after every bit, and it suffices to keep track of the active tours. The excess of $U\in tF$ for $c$ is $c(U)-t\mu$. In particular, the excess of a tour $x$ is $c(x)-\mu$.

A pool is a vector $M\in tF$ with $1\le t\le p$, and $t$ is its size. A pool is admissible for $c$ if its excess is at most $2^{p-1}n$. A list of pools is valid for $c$ if all its pools are admissible for $c$ and every tour in $\cA(c)$ is covered by at least one of them.

\subsection{Finding the new minimum}\label{sec:minimum}

Let $\beta\in\bits^m$ hold the next bit of each edge cost, so that the next prefix cost is $c'=2c+\beta$, and write $\beta(U)=\sum_e\beta_eU_e$. Let
\[
   \mu'=\min_{x\in F}c'(x),\qquad \delta=\mu'-2\mu,
\]
The queries below test costs with condition (c) of \cref{sec:interface}, whose modulus is $Q=(2^p+1)n+1$.

\begin{lemma}[One bit]\label[lemma]{lem:onebit}
Let $\cC$ be a list valid for $c$.
\begin{enumerate}[label=\textup{(\roman*)}]
\item $0\le\delta\le n$ and $\cA(c')\subseteq\cA(c)$.
\item For every pool $M\in\cC$ of size $t$ and every decomposition $M=y_1+\cdots+y_t$ into tours, $0\le c'(y_1)-2\mu\le Q-1$. Hence $(c'(y_1)-2\mu)\bmod Q=c'(y_1)-2\mu$.
\item $\delta$ is the least $\theta\in\{0,\ldots,n\}$ such that some $M\in\cC$ has a decomposition with $(c'(y_1)-2\mu)\bmod Q=\theta$. For every decomposition of every pool of $\cC$, the tour $y_1$ is active for $c'$ if and only if $(c'(y_1)-2\mu)\bmod Q\in[\delta,\delta+n]$.
\item Given $\cC$ and $\mu$, we can find $\delta$ with at most $(n+1)|\cC|$ feasibility queries, and then a tour of cost $\mu'$ with $O(pm)$ further queries. Each of these queries takes time $2^{O(pm/\sqrt{\log n})}(n+B_{\rm int})^{O(1)}$ by \cref{lem:query}.
\end{enumerate}
\end{lemma}

\paragraph{Proof overview.}
Parts (i) and (ii) are the inequalities of \cref{sec:ov-bits,sec:ov-onebit}. A tour that is not active stays inactive, and by the excess bound of \cref{lem:excess} below, a covered tour has bounded excess before the bit, so its new cost above $2\mu$ fits below the modulus. Part (iii) follows because every tour active for $c'$, in particular a new minimizer, is covered by the old list and can be placed first in a decomposition. Part (iv) turns (iii) into queries.

\subsection{Proof of \texorpdfstring{\cref{lem:onebit}}{Lemma 4.1}}\label{sec:excess}

\begin{lemma}[Excess bound]\label[lemma]{lem:excess}
Let $V\in t'F$ and $U\in tF$ with $t\le t'$ and $V-U\in(t'-t)F$. Then
\[
   0\le c(U)-t\mu\le c(V)-t'\mu .
\]
In particular, every tour covered by a pool admissible for $c$ costs between $\mu$ and $\mu+2^{p-1}n$.
\end{lemma}

\begin{proof}
Both $U$ and $V-U$ are sums of tours, each of cost at least $\mu$, so $c(U)\ge t\mu$ and $c(V-U)\ge(t'-t)\mu$. The two excesses add up to $c(V)-t'\mu$. For the second claim, take $V$ to be the pool and $U$ a tour it covers.
\end{proof}

So the cost of a tour covered by an admissible pool is determined by its residue modulo $2^{p-1}n+1$. The proof of \cref{lem:onebit} applies this to the next prefix costs.

\begin{proof}[Proof of \cref{lem:onebit}]
(i) Every tour satisfies $0\le\beta(x)\le n$, so $2c(x)\le c'(x)\le2c(x)+n$. Applying this to a tour of cost $\mu$ gives $\mu'\le2\mu+n$, and $\mu'\ge2\mu$ since $c'(x)\ge2c(x)\ge2\mu$ for every tour. If $c(x)>\mu+n$, then $c'(x)\ge2c(x)\ge2\mu+2n+2>\mu'+n$, so $x\notin\cA(c')$.

(ii) The pool $M$ is admissible for $c$, so \cref{lem:excess} gives $0\le c(y_1)-\mu\le2^{p-1}n$. Hence
\[
   0\le c'(y_1)-2\mu=2\bigl(c(y_1)-\mu\bigr)+\beta(y_1)\le2^pn+n=Q-1 .
\]

(iii) Every tour $y$ satisfies $c'(y)-2\mu\ge\mu'-2\mu=\delta$, so by (ii) no decomposition of a pool of $\cC$ has residue below $\delta$. A tour $x^\star$ of cost $\mu'$ lies in $\cA(c')$, hence in $\cA(c)$ by (i), so some $M\in\cC$ covers it and has a decomposition with $y_1=x^\star$, whose residue is $\delta$ by (ii). Finally, $y_1$ is active for $c'$ exactly when $c'(y_1)\le\mu'+n$, that is, when $c'(y_1)-2\mu\in[\delta,\delta+n]$, and by (ii) we may replace $c'(y_1)-2\mu$ by its residue.

(iv) For $\theta=0,\ldots,n$ in order and for each $M\in\cC$ of size $t$, ask whether tour variables $y_1,\ldots,y_t$ exist with
\[
   y_1+\cdots+y_t=M,\qquad (c'(y_1)-2\mu)\bmod Q=\theta .
\]
These are conditions (b) and (c) of \cref{sec:interface}. By (iii) the first success gives $\delta$. Keeping that pool and $\theta=\delta$, \cref{lem:query} recovers $y_1$ by fixing its bits one at a time, and $y_1$ has cost $\mu'$ by (ii). Each query has $t\le p$ tour variables, so $s_0=O(pm)$ in \cref{lem:query}, which gives the stated time.
\end{proof}

By (i), the list $\cC$ still covers $\cA(c')$, but its pools need not be admissible for $c'$. For $M\in\cC$ of size $t$,
\[
   c'(M)-t\mu'=2\bigl(c(M)-t\mu\bigr)+\beta(M)-t\delta\le2\bigl(c(M)-t\mu\bigr)+tn,
\]
so the excess can double at every bit. \Cref{sec:walk} builds a new list that is valid for $c'$.

\section{Rebuilding the list}\label{sec:walk}

This section proves the following lemma, which replaces the list after every bit. We keep the notation of \cref{sec:pools,sec:minimum}, and recall $\gamma=\ceil{\log(p+1)}$ and $\lambda=m\gamma$ from \cref{sec:interface}.

\begin{lemma}[Rebuilding the list]\label[lemma]{lem:rebuild}
Let $c'=2c+\beta$, $\mu$ and $\delta$ be as in \cref{sec:minimum}, and let $\cC$ be a list valid for $c$. Let $0<\eta\le1/2$, and put $\tau_p=p(p+1)/2$,
\[
   N=\bigl((\tau_p+1)(p+1)\bigr)^m,\qquad
   R=8^p\ceil{N^{1/p}}\bigl(m+\ceil{\log(1/\eta)}\bigr).
\]
A randomized procedure outputs a list of at most $pR$ pools, all admissible for $c'$. With probability at least $1-\eta$ this list is valid for $c'$. The procedure makes at most $(2\lambda+3)pR|\cC|$ feasibility queries, each on at most $2p-1$ tour variables with modulus $Q$. Before the first bit, for the prefix cost $0$ and without an old list, the same holds with $|\cC|$ replaced by one and with queries on at most $p$ tour variables.
\end{lemma}

\paragraph{Proof overview.}
We run $R$ independent random walks of $p$ steps, defined in \cref{sec:walkdef}, and output every pool they produce. Each step draws a pool from a set $D_i(V_i)$ determined by the state $V_i$ of the walk. The weights in the state make every drawn pool a possible backward step from the next state (\cref{lem:walk}). Comparing forward and backward runs shows that, for uniform draws, a fixed active tour is covered at a uniformly random step with probability at least $N^{-1/p}$ (\cref{lem:cover}). Hashing gives draws that return each vector with at least an eighth of its uniform probability (\cref{sec:draw}), and a union bound over the tours completes the proof (\cref{sec:rebuildproof}).

\subsection{The walk}\label{sec:walkdef}

In this section, active means active for $c'$, and we write $A=\cA(c')$, which is nonempty. For $i\ge0$ and $V\in\Z^m$ let
\[
   B_i(V)=\Bigl\{\sum_{j=1}^ix_j:\ x_1,\ldots,x_i\in F,\ \sum_{j=1}^ijx_j=V\Bigr\},\qquad
   D_i(V)=\{x+U:\ x\in A,\ U\in B_i(V)\},
\]
so that $B_0(0)=\{0\}$ and $B_0(V)=\varnothing$ for $V\ne0$. Both are sets of distinct vectors. A walk starts from $V_0=0$. At each step $i=0,1,\ldots,p-1$ it draws a vector $Y_i\in D_i(V_i)$ by a randomized rule, outputs $Y_i$ as a pool, and sets $V_{i+1}=V_i+Y_i$. Thus $V_i$ is the sum of the pools drawn before step $i$, which have sizes $1,\ldots,i$, so $V_i$ is a sum of $\tau_i=i(i+1)/2$ tours.

\begin{lemma}[Walk invariants]\label[lemma]{lem:walk}
Whatever rule a walk uses to draw from $D_i(V_i)$, the following hold for $0\le i\le p-1$.
\begin{enumerate}[label=\textup{(\roman*)}]
\item $Y_i\in B_{i+1}(V_{i+1})$.
\item $B_i(V_i)$ and $D_i(V_i)$ are nonempty.
\item $c'(V_i)-\tau_i\mu'\le(2^i-1)n$, and $Y_i$ is a pool of size $i+1$ whose excess for $c'$ is at most $2^in\le2^{p-1}n$. In particular, $Y_i$ is admissible for $c'$.
\end{enumerate}
\end{lemma}

\begin{proof}
(i) Write $Y_i=x+\sum_{j=1}^ix_j$ with $x\in A$ and $\sum_jjx_j=V_i$. Then $V_{i+1}=x+\sum_{j=1}^i(j+1)x_j$, so the tuple $(x,x_1,\ldots,x_i)$ shows that $Y_i\in B_{i+1}(V_{i+1})$.

(ii) We have $B_0(V_0)=\{0\}$, and for $i\ge1$ part (i) gives $Y_{i-1}\in B_i(V_i)$. Since $A$ is nonempty, so is $D_i(V_i)$.

(iii) Put $\phi_i=c'(V_i)-\tau_i\mu'$. If $\sum_jjx_j=V_i$ with $x_j\in F$, then $\phi_i=\sum_jj\bigl(c'(x_j)-\mu'\bigr)$, a sum of nonnegative terms. For $Y_i=x+\sum_jx_j$ as in (i), the excess of $Y_i$ is
\[
   c'(Y_i)-(i+1)\mu'=\bigl(c'(x)-\mu'\bigr)+\sum_{j=1}^i\bigl(c'(x_j)-\mu'\bigr)\le n+\phi_i,
\]
since $x$ is active and every weight $j$ is at least one. Moreover $\phi_{i+1}=\phi_i+c'(Y_i)-(i+1)\mu'\le2\phi_i+n$. Since $\phi_0=0$, induction gives $\phi_i\le(2^i-1)n$, and the excess of $Y_i$ is at most $2^in$.
\end{proof}

\subsection{Coverage}\label{sec:cover}

We first analyze the ideal walk, which draws $Y_i$ uniformly from $D_i(V_i)$, independently of the earlier draws. The draws of \cref{sec:draw} give each vector of $D_i(V_i)$ probability at least $1/(8|D_i(V_i)|)$, and \cref{sec:rebuildproof} shows that this suffices.

\begin{lemma}[Coverage]\label[lemma]{lem:cover}
Let $z\in A$, and let $i^\ast$ be uniform in $\{0,\ldots,p-1\}$ and independent of the ideal walk. Then
\[
   \Pr(Y_{i^\ast}\text{ covers }z)\ge N^{-1/p}.
\]
\end{lemma}

\begin{proof}
Write $b_i=|B_i(V_i)|$ and $d_i=|D_i(V_i)|$. These are positive for $i\le p-1$ by \cref{lem:walk}(ii), and $b_p\ge1$ since $Y_{p-1}\in B_p(V_p)$ by \cref{lem:walk}(i). A run is a sequence $(Y_0,\ldots,Y_{p-1})$ that the ideal walk produces with positive probability, and its final state is $V_p=Y_0+\cdots+Y_{p-1}$. The probability of a run is $\prod_{i=0}^{p-1}d_i^{-1}$, with each $d_i$ evaluated along the run.

Fix a vector $\bar V$ and consider the following backward process. Start with $\bar V_p=\bar V$. For $i=p,p-1,\ldots,1$, stop if $B_i(\bar V_i)$ is empty, and otherwise choose $Z_{i-1}$ uniformly from $B_i(\bar V_i)$ and set $\bar V_{i-1}=\bar V_i-Z_{i-1}$. Let $(Y_0,\ldots,Y_{p-1})$ be a run with final state $\bar V$. By \cref{lem:walk}(i), the choices $Z_{i-1}=Y_{i-1}$ for $i=p,\ldots,1$ are a possible outcome of the backward process. Along this outcome $\bar V_i=V_i$, so its probability is $\prod_{i=1}^pb_i^{-1}$. Distinct runs give distinct outcomes, hence
\[
   \sum_{\text{runs with final state }\bar V}\ \prod_{i=1}^p\frac1{b_i}\le1 .
\]
Since $b_0=1$ and $b_p=|B_p(\bar V)|$ depends only on the final state $\bar V$,
\[
   \E\prod_{i=0}^{p-1}\frac{d_i}{b_i}
   =\sum_{\text{runs}}\ \prod_{i=0}^{p-1}\frac1{b_i}
   =\sum_{\bar V}|B_p(\bar V)|\sum_{\text{runs with final state }\bar V}\ \prod_{i=1}^p\frac1{b_i}
   \le\sum_{\bar V}|B_p(\bar V)| .
\]
A final state has the form $\sum_{j=1}^pjx_j$ with $x_j\in\bits^m$, so each of its coordinates lies in $\{0,\ldots,\tau_p\}$, and $|B_p(\bar V)|\le|pF|\le(p+1)^m$. The expectation is therefore at most $N$.

Given $V_i$, the vectors $z+U$ with $U\in B_i(V_i)$ are $b_i$ distinct elements of $D_i(V_i)$, and each covers $z$ because $(z+U)-z=U\in iF$. So $Y_i$ covers $z$ with conditional probability at least $b_i/d_i$. Averaging over $i$, and then applying the arithmetic--geometric mean inequality and Jensen's inequality for the convex function $u\mapsto u^{-1/p}$ on $(0,\infty)$, we obtain
\[
   \Pr(Y_{i^\ast}\text{ covers }z)
   \ge\E\Bigl[\frac1p\sum_{i=0}^{p-1}\frac{b_i}{d_i}\Bigr]
   \ge\E\Bigl[\Bigl(\prod_{i=0}^{p-1}\frac{d_i}{b_i}\Bigr)^{-1/p}\Bigr]
   \ge\Bigl(\E\prod_{i=0}^{p-1}\frac{d_i}{b_i}\Bigr)^{-1/p}
   \ge N^{-1/p}. \qedhere
\]
\end{proof}

\subsection{Drawing from \texorpdfstring{$D_i(V_i)$}{D\_i(V\_i)}}\label{sec:draw}

The counting queries see decompositions, and a vector of $D_i(V_i)$ may have many more decompositions than another. To draw every vector with probability at least a constant times $1/|D_i(V_i)|$, we hash the vectors themselves. Each coordinate of a vector in $D_i(V_i)$ is at most $i+1\le p$, so writing each coordinate in $\gamma$ bits and concatenating them encodes the vector by a string of $\lambda$ bits.

\begin{lemma}[Existence tests]\label[lemma]{lem:membership}
Given $V$, $0\le i\le p-1$, some prescribed bits and a hash $h$ from \cref{lem:hash} with $0\le u\le\lambda+2$ output bits, we can decide whether $D_i(V)$ contains a vector whose encoding has the prescribed bits and hash value $0^u$, with at most $|\cC|$ feasibility queries on at most $2p-1$ tour variables with modulus $Q$.
\end{lemma}

\begin{proof}
For each $M\in\cC$ of size $t$, ask whether tour variables $y_1,\ldots,y_t$ and $x_1,\ldots,x_i$ exist with
\[
   y_1+\cdots+y_t=M,\qquad \sum_{j=1}^ijx_j=V,\qquad (c'(y_1)-2\mu)\bmod Q\in[\delta,\delta+n],
\]
such that the aggregate $y_1+x_1+\cdots+x_i$ has the prescribed bits and hash value. These are conditions (b), (c) and (d) of \cref{sec:interface}, with $t+i\le2p-1$ tour variables and an aggregate of $i+1\le p$ tour variables. By \cref{lem:onebit}(iii), the residue condition holds exactly when $y_1$ is active, and by \cref{lem:onebit}(i) every active tour is covered by a pool of $\cC$ and can be placed first in its decomposition. Hence some query succeeds if and only if $D_i(V)$ contains the required vector.
\end{proof}

Before the first bit every tour is active, and one query with a single free tour variable in place of $y_1,\ldots,y_t$ suffices. \Cref{lem:draw} in \cref{app:hash} turns these existence tests into a draw. If $D_i(V)$ is nonempty, as it is at every state of a walk (\cref{lem:walk}(ii)), it returns a vector of $D_i(V)$ after at most $2\lambda+3$ existence tests, and returns each vector of $D_i(V)$ with probability at least $1/(8|D_i(V)|)$.

\subsection{Proof of \texorpdfstring{\cref{lem:rebuild}}{Lemma 5.1}}\label{sec:rebuildproof}

Run $R$ independent walks, drawing each $Y_i$ by \cref{lem:draw} with fresh randomness and the tests of \cref{lem:membership}, and output all $pR$ pools. By \cref{lem:walk}(iii), every output pool is admissible for $c'$, whatever the random choices.

Fix $z\in A$ and one walk. Every run of the ideal walk is produced by these draws with probability at least $\prod_{i=0}^{p-1}(8d_i)^{-1}$, which is $8^{-p}$ times its probability under the ideal walk. Summing over the runs in which some $Y_i$ covers $z$ and applying \cref{lem:cover},
\[
   \Pr(\text{the walk covers }z)
   \ge8^{-p}\Pr_{\rm ideal}(\text{some }Y_i\text{ covers }z)
   \ge8^{-p}\Pr_{\rm ideal}(Y_{i^\ast}\text{ covers }z)
   \ge\frac{1}{8^p\ceil{N^{1/p}}}.
\]
The $R$ walks are independent, so $z$ remains uncovered with probability at most
\[
   \exp\Bigl(-\frac{R}{8^p\ceil{N^{1/p}}}\Bigr)\le\exp\bigl(-m-\log(1/\eta)\bigr)\le e^{-m}\eta .
\]
A union bound over the at most $2^m$ active tours shows that the list is valid for $c'$ with probability at least $1-\eta$.

Each walk makes $p$ draws, and each draw makes at most $2\lambda+3$ existence tests, each of at most $|\cC|$ feasibility queries. This gives the bound on the number of queries. The integer $\ceil{N^{1/p}}$ is the least integer whose $p$-th power is at least $N$, and binary search finds it. Before the first bit, the same argument applies with every tour active and one query per existence test.\qed

\section{Proof of the main theorem}\label{sec:finish}

In this section we prove \cref{thm:main}, which we restate below.

\begin{mainrestated}
Assume the ETH counting algorithm (\cref{thm:counting}). On simple $n$-vertex digraphs with arbitrary real edge costs, there is a randomized ATSP algorithm running in time $2^{O(n\log\log n/(\log n)^{1/8})}=2^{o(n)}$ with unit-cost exact additions and comparisons of reals. If the input consists of rational costs of total bit length $B$, the algorithm runs in $2^{O(n\log\log n/(\log n)^{1/8})}B^{O(1)}$ time. The algorithm decides feasibility exactly. On feasible inputs it always returns a tour, which is optimal with probability at least $2/3$.
\end{mainrestated}

\paragraph{Proof overview.}
\Cref{alg:whole} runs the bit-by-bit method on every subgraph listed by \cref{lem:sparsify} and returns the cheapest tour it verifies. On one subgraph, it builds a list for the prefix cost zero, and at every bit it finds the new minimum by \cref{lem:onebit} and rebuilds the list by \cref{lem:rebuild}. If all lists are valid, the minimum after the last bit is the optimum, and \cref{lem:onebit} recovers an optimal tour. Given that the earlier lists are valid, each list is invalid with probability at most $\eta\le1/(3L)$, so all $L$ lists are valid with probability at least $2/3$. The running time is the number of queries times the time of one query, and the choice of $p$ and $q$ below balances the length of the lists against the time of a query (\cref{tab:time}).

We first state the algorithm and then prove the theorem. Set
\[
   q=\floor{(\log n)^{1/8}},\qquad p=q^2 .
\]
We assume that $n\ge n_0$ for a constant $n_0$ such that $q\ge3$, $p\le\log n$ and the arity bounds in the proof of \cref{lem:query} hold. Smaller inputs are solved by enumerating the tours, with $O(1)$ operations on the costs.

\begin{algorithm}[H]
\caption{Randomized ATSP with arbitrary real costs}\label{alg:whole}
\begin{algorithmic}[1]
\Require A directed graph $G$ with $n$ vertices and edge costs $w$.
\State If $G$ has fewer than $n$ edges, report infeasibility and stop.
\State Form $L$-bit integer costs $W$ that preserve the order of tours (\cref{sec:costs}).
\State Set $\eta\gets2^{-\ceil{\log(3L)}}$ and start an empty set of candidates.
\For{each subgraph $H$ listed by \cref{lem:sparsify} on $(G,W)$ with parameter $q$}
  \State If $H$ has fewer than $n$ edges or no tour (\cref{lem:query}), skip $H$.
  \State Recover a tour $x_0$ of $H$ and save it as the candidate of $H$.
  \State Build a list $\cC$ for the prefix cost $c^{(0)}=0$ by \cref{lem:rebuild}. Set $\mu\gets0$.
  \For{$\ell=0,\ldots,L-1$}
    \State Set $c\gets c^{(\ell)}$ and $c'\gets c^{(\ell+1)}$. Find $\delta$ by \cref{lem:onebit} and set $\mu'\gets2\mu+\delta$.
    \If{$\ell+1=L$}
      \State Recover a tour $x^\star$ of cost $\mu'$ by \cref{lem:onebit}(iv), verify it, save it as the candidate of $H$, and leave the inner loop.
    \EndIf
    \State Replace $\cC$ by the list of \cref{lem:rebuild} for $c,c',\mu,\delta,\eta$. Set $\mu\gets\mu'$.
  \EndFor
\EndFor
\State If there are no candidates, report infeasibility. Otherwise return a cheapest candidate.
\end{algorithmic}
\end{algorithm}

Once $x_0$ is saved, any detected failure ends the computation on $H$ and leaves $x_0$ as its candidate. A failure is detected when no residue $\theta\le n$ is found in \cref{lem:onebit}, or when a recovered tour does not have the claimed prefix cost. A list that misses an active tour may go undetected, and we bound the probability of the first such error. After such an error every draw still returns a vector. The tour $y_1$ found by \cref{lem:onebit}(iv) has residue exactly the computed $\delta$, so it passes the residue condition of \cref{lem:membership}. Every vector that a walk draws is a tour plus an element of $B_i(V_i)$, so the proof of \cref{lem:walk}(i) still shows that $B_i(V_i)$ is nonempty at every step, and every set from which a walk draws is nonempty. All loops have fixed caps, so the running time bound below holds on every execution.

\begin{proof}[Proof of \cref{thm:main}]
The reduction of \cref{sec:costs} preserves every comparison between tours. The test in line~5 is exact by \cref{lem:query}, so by \cref{lem:sparsify} the set of candidates is empty precisely when the input has no tour. Every candidate is a verified tour, so the algorithm decides feasibility exactly and always returns a tour on feasible inputs.

Suppose the input has a tour, and fix a listed subgraph $H$ that contains a minimum-cost tour of the input. On $H$ the algorithm builds $L$ lists, one before the first bit and one after each of the first $L-1$ bits. If all of them are valid, then by induction on $\ell$ and \cref{lem:onebit} the algorithm computes the minimum correctly after every bit, and after the last bit it recovers a tour of cost $\min_{x}W(x)$, which is optimal for the input. By \cref{lem:rebuild}, every list is valid with conditional probability at least $1-\eta$, given that all earlier lists were valid, since the algorithm then uses the correct values of $\mu$ and $\delta$. A union bound over the first invalid list gives failure probability at most $L\eta\le1/3$. No candidate from another subgraph is cheaper than an optimal tour, so no union bound over the subgraphs is needed. Keeping the cheapest answer of $k$ independent runs reduces the error probability to $3^{-k}$.

For the running time, consider a listed subgraph with $m\ge n$ edges, so $m\le128nq$ by \cref{lem:sparsify}. Since $\tau_p+1\le(p+1)^2$, we have $\log N\le3m\log(p+1)$, and with $p=q^2$
\[
   \frac{\log N}{p}=O\Bigl(\frac{nq\log q}{q^2}\Bigr)=O\Bigl(\frac{n\log q}{q}\Bigr).
\]
As $8^p=2^{3q^2}$ and $\lambda=O(m\log p)$, every list has at most $pR=2^{O(n\log q/q)}\poly(n,\log L)$ pools. Per bit, \cref{lem:onebit} makes at most $(n+1)|\cC|+O(pm)$ queries and \cref{lem:rebuild} at most $(2\lambda+3)pR|\cC|$, which is $2^{O(n\log q/q)}\poly(n,\log L)$ queries in total. There are $L\le B_{\rm int}$ bits.

Every query uses $r\le2p-1$ tour variables, so $s_0=rm+m\log(p+1)=O(nq^3)$, and by \cref{lem:query} it takes time $2^{O(nq^3/\sqrt{\log n})}(n+B_{\rm int})^{O(1)}$. Since $q^4\le\sqrt{\log n}$, this is $2^{O(n/q)}(n+B_{\rm int})^{O(1)}$. \Cref{tab:time} collects the bounds, which add up to
\[
   2^{O(n\log q/q)}(n+B_{\rm int})^{O(1)}=2^{O(n\log\log n/(\log n)^{1/8})}(n+B_{\rm int})^{O(1)} .
\]
For real costs, the reduction of \cref{sec:costs} uses polynomially many exact real operations and polynomial discrete time. Since $m_0\le n(n-1)$, $B_{\rm int}$ is polynomial in $n$, and the polynomial factor is absorbed in the exponent. For rational costs, $B_{\rm int}$ is polynomial in the input length $B$, which gives the stated bound.
\end{proof}

\begin{table}[H]
\centering\small
\caption{Contributions to the logarithm of the running time, omitting polynomial factors in $n+B_{\rm int}$.}\label{tab:time}
\renewcommand{\arraystretch}{1.16}
\begin{tabular*}{\linewidth}{@{\extracolsep{\fill}}lll@{}}
\toprule
Operation & General bound & With $p=q^2$, $q=\floor{(\log n)^{1/8}}$\\
\midrule
Listing the subgraphs & $O(n\log q/q)$ & $O(n\log q/q)$\\
Queries per subgraph & $O(m\log(p+1)/p+p)$ & $O(n\log q/q)$\\
Time of one query & $O(s_0/\sqrt{\log n})$ with $s_0=O(pm)$ & $O(n/q)$\\
\bottomrule
\end{tabular*}
\end{table}

The deterministic Hamiltonicity algorithm of Koana, Kumabe and Nederlof~\cite[Theorem~1.2]{kkn} runs in polynomial space. Our algorithm stores a list of up to $2^{O(n\log q/q)}\poly(n,\log L)$ pools, each of $O(m\log p)$ bits, and the sparsification of \cref{app:sparse} stores $2^{O(n\log q/q)}$ matchings, so it uses $2^{o(n)}$ space for real costs and $2^{o(n)}B^{O(1)}$ space for rational costs. We do not know whether ATSP with arbitrary costs can be solved in $2^{o(n)}$ time and polynomial space.

\section*{Use of AI}
We used ChatGPT Astra 6.3 and Claude Opus 5.5 extensively in this work. This included exploring possible algorithms, developing constructions and proofs, searching the literature, and drafting and revising the manuscript. The paper was written in conjunction with a long conversation with Claude Opus 5.5. We had a substantial role in reading the text and in deciding its content, style and presentation. We also used separate model sessions to review arguments and to check examples by enumeration on small graphs. These checks do not establish the asymptotic guarantees.

ChatGPT Astra 6.3 gave us the core of the algorithm, reading the costs bit by bit and covering the near-optimal tours by pools, on 13 December 2026. Jabal Ameli, Mohrin, Nederlof and Wang report that on 3 December 2026 ChatGPT gave them an $O^*((2-\varepsilon)^n)$-time algorithm for TSP with the same outline as their final one, and that on 12 December 2026 ChatGPT Astra 6.3 gave them a deterministic subexponential algorithm, and afterwards the simpler randomized one they present~\cite[AI Disclosure]{jmnw}. The angles are similar because both groups worked with ChatGPT Astra 6.3. The constructions after the core idea differ. We work directly with tours and rebuild the list of pools by random walks, while they work with weighted constraint satisfaction problems and rebuild their lists by sampling and a covering argument from additive combinatorics. We can share our model transcripts upon request.

The technical overview grew out of talking through the proof with an AI assistant and then reconstructing the argument in our own words. Readers can learn the paper the same way by giving an assistant this paper together with the study prompt at \url{https://tonywusite.vercel.app/resources/ATSP_study/}, also included as \texttt{anc/study\_prompt.md} in the ancillary files of this arXiv submission. It contains a summary of the argument and questions on each of its parts, to be taken in any order that respects their dependencies.

\appendix

\section{Hashing distinct vectors}\label[appendix]{app:hash}

A vector may have many more decompositions into tours than another, and the counting queries see decompositions. To draw every vector with probability at least a constant fraction of the uniform probability, we hash its binary encoding and ask only whether some decomposition produces a vector with hash value zero. We first show that the hash can be checked within the size bound of \cref{lem:query}, and then prove the sampling guarantee used in \cref{sec:walk}.

\subsection{A hash with linearly many bit occurrences}

A random binary matrix followed by a random shift gives pairwise independence, but checking each output bit separately can take quadratically many occurrences. We arrange the input in a square array so that one test can check a whole row or column at a time.

\begin{lemma}\label[lemma]{lem:hash}
For $\lambda\ge1$ and $0\le u\le\lambda+2$ there is a family of
hashes $h:\bits^\lambda\to\bits^u$ that can be sampled in polynomial
time and for which the images of any two distinct inputs are independent
and uniform. For fixed $h$, the condition $h(x)=0^u$ can be checked by
Boolean tests with $O(\lambda)$ total bit occurrences and maximum arity
$O(\sqrt{\lambda\log(\lambda+2)})$. The tests have polynomial-time
evaluators. On each input there is at most one satisfying assignment to
the auxiliary bits.
\end{lemma}

\begin{proof}
Set $f=\ceil{\log(4(\lambda+2))}$ and
$\kappa=\ceil{\sqrt{(\lambda+2)/f}}$. Work over $\F_{2^f}$, representing
each element by $f$ bits. We can find an irreducible binary polynomial
of degree $f$ by enumerating monic candidates and testing for factors
of degrees $1$ through $\floor{f/2}$. This takes polynomial time in
$\lambda$ since $2^f=O(\lambda+2)$. Pad the input on the right with
zeros to $\kappa^2f$ bits and read it as a $\kappa\times\kappa$ matrix
$X$. This leaves room for all $u$ output bits since
$\lambda+2\le\kappa^2f=O(\lambda)$.

Let $\mathsf V$ be a $2\kappa\times\kappa$ Vandermonde matrix at $2\kappa$
distinct field elements, possible since $2^f\ge2\kappa$. Write its
rows as $\mathsf v_i^\top$. Choose independent uniform matrices $\mathsf R$ and $\mathsf C$
of sizes $2\kappa\times2\kappa$ and $\kappa\times\kappa$, respectively.
The hash consists of the first $u$ bits of
\[
    Y(X)=\mathsf V^\top\bigl(\mathsf R\odot(\mathsf VX\mathsf V^\top)\bigr)\mathsf V+\mathsf C,
\]
where $\odot$ denotes entrywise multiplication.

For two inputs with difference $\mathsf D=X-X'\ne0$, consider the linear map
\[
    \mathsf R\longmapsto Y(X)-Y(X')
       =\sum_{i,j}\mathsf R_{ij}(\mathsf v_i^\top \mathsf D \mathsf v_j)\,\mathsf v_i \mathsf v_j^\top.
\]
At least $\kappa+1$ rows of $\mathsf V\mathsf D$ are nonzero, since any $\kappa$ rows
of $\mathsf V$ form a basis. Choose $\kappa$ such indices $i$. For each of
them the same argument gives at least $\kappa+1$ indices $j$ with
$\mathsf v_i^\top \mathsf D \mathsf v_j\ne0$. The corresponding $\mathsf v_j$ span $\F_{2^f}^\kappa$,
so for this $i$ the image contains every matrix $\mathsf v_i w^\top$ with $w\in\F_{2^f}^\kappa$. As the
chosen $\mathsf v_i$ form a basis, the map is onto. Thus the difference is
uniform. Conditional on $\mathsf R$, the shift $\mathsf C$ makes $Y(X)$ uniform, so
$Y(X)$ is independent of the difference. This proves that the two
outputs are independent and uniform, also after truncation.

Store each intermediate matrix in its canonical binary encoding.
The sampled matrices are constants in the test descriptions. For a
left multiplication use one test per column, reading the column before
and after multiplication. For a right multiplication do the same with
rows. Each test reads at most $3\kappa f$ bits, and each stage uses
$O(\kappa^2f)$ occurrences. Entrywise multiplication, addition, padding
and checking the first $u$ bits against zero fit the same bounds. There
are constantly many stages and all intermediate values are forced by
the input.
\end{proof}

\subsection{Drawing one vector}

\begin{lemma}[One draw]\label[lemma]{lem:draw}
Let $\lambda\ge1$, let $\cX\subseteq\bits^\lambda$ be nonempty and put $k=|\cX|$. Suppose we can test whether $\cX$ contains a string with prescribed bits and hash value $0^u$, for any hash $h$ from \cref{lem:hash} and any $0\le u\le\lambda+2$. A randomized procedure makes at most $2\lambda+3$ such tests and returns a string of $\cX$. Each $y\in\cX$ is returned with probability at least $1/(8k)$.
\end{lemma}

\begin{proof}
This is the isolation argument of Valiant and Vazirani~\cite{vv}. For each length $u=0,\ldots,\lambda+2$, draw an independent hash $h_u$ with $u$ output bits, and call the set of $y\in\cX$ with $h_u(y)=0^u$ the zero bucket at length $u$. The bucket at length zero is all of $\cX$. Find the largest length $u^\ast$ with a nonempty zero bucket by testing the lengths $u=\lambda+2,\lambda+1,\ldots,0$ in this order and stopping at the first success. Nonemptiness need not be monotone in $u$, since the hashes are independent. The bucket at length zero is nonempty, so this takes at most $\lambda+3$ tests. Then recover a string in this bucket by fixing its bits in order, choosing zero whenever the resulting prefix still admits a string in the bucket. This takes at most $\lambda$ further tests and returns a string of $\cX$.

Fix $y\in\cX$. For the analysis let $u_0=\ceil{\log(2k)}\le\lambda+1$ and $t=k2^{-u_0}$, so that $1/4<t\le1/2$. The string $y$ lies in the zero bucket at length $u_0$ with probability $2^{-u_0}=t/k$. Conditional on this, by pairwise independence, each other string of $\cX$ lies in the same bucket with probability $2^{-u_0}$, so $y$ is alone in its bucket with conditional probability at least $1-(k-1)2^{-u_0}\ge1-t$. Independently, the probability that some zero bucket at a length $u>u_0$ is nonempty is at most $\sum_{u>u_0}k2^{-u}=t$. When $y$ is alone in its bucket at length $u_0$ and all longer zero buckets are empty, the procedure stops at $u^\ast=u_0$ and must return $y$. Hence
\[
   \Pr(\text{the procedure returns }y)\ge\frac{t(1-t)^2}{k}\ge\frac1{8k},
\]
since the minimum of $t(1-t)^2$ on $[1/4,1/2]$ is attained at $t=1/2$. Each test concerns the existence of a string, so the number of decompositions of a string never enters the calculation.
\end{proof}

\section{Preserving a minimum tour}\label[appendix]{app:sparse}

Ajaykrishnan E S et al.~\cite[Section~3]{after} build their family of matchings by brute force, which takes time $n^{O(n/q)}$ at our degrees, and~\cite[Section~5]{after} outlines how representative families give a faster construction. We give such a construction. It follows their argument, keeps a matching only if its vector $f_P$ below is linearly independent of the vectors kept before, and tracks the number of edges, which determines the length of a pool vector, and both degrees, which control how many bits a test reads at once.

\begin{proof}[Proof of \cref{lem:sparsify}]
Put $\ell_*=\ceil{n/q}$ and $D_{\max}=64q^2$.
Fix an order on the vertices. Number the $m$ edges of $G$ $0,\ldots,m-1$,
and give the edge with index $i$ and cost $a$ the weight $2^ma+2^i$,
which adds $m<n^2$ bits to each cost. Ordering sets of edges by
total weight orders them first by total cost and then by the sum
of $2^i$ over their edge indices, and this is a strict total order.
Adding the same set of edges to two sets preserves their order
provided it is disjoint from both.

If a tour exists, write $T^\star$ for the first tour in this order.
We will list a small family of $\ell_*$-edge sets containing
every $\ell_*$-edge subset of $T^\star$. We then use edge
frequencies in subfamilies of this list to construct the sparse graphs.
Neither step needs to know $T^\star$.

\paragraph{Which sets of edges to retain.}
Take two vertex sets $X,Y$ of the same size $t\le\ell_*$, possibly
overlapping. A matching from $X$ to $Y$ is a bijection $P:X\to Y$
using edges of the graph. To determine which matchings can complete
a given collection of paths to a tour, associate to $P$ the vector
$f_P\in\F_2^{4^t}$ with coordinates
\[
    f_P(A,C)=\ind{P(A)=C},
    \qquad A\subseteq X,\quad C\subseteq Y.
\]
Start with the empty matching for $(\varnothing,\varnothing)$ and process
$t=1,\ldots,\ell_*$ in order. For every pair $(X,Y)$ with $|X|=|Y|=t$,
let $u=\max X$. For each edge $uv$ of $G$ with $v\in Y$, extend every
retained matching from $X\setminus\{u\}$ to $Y\setminus\{v\}$ by $uv$.
Scan the resulting candidates for $(X,Y)$ in increasing order of
total weight. Keep a candidate precisely when its vector is
linearly independent of those already kept for $(X,Y)$. This leaves
at most $4^t$ matchings for each pair.

\paragraph{Why every restriction of the first tour survives.}
We show by induction on $t$ that for $0\le t\le\ell_*$, every
$t$-edge subset of $T^\star$ is retained for its set of tails and its
set of heads. For $t=0$ this is the empty matching.
Let $P:X\to Y$ be a restriction of $T^\star$ to $t\ge1$ edges.
Removing the edge leaving $\max X$ gives a retained matching by
induction, so $P$ is a candidate. Deleting $P$ from $T^\star$
leaves $t$ paths from $Y$ to $X$, with the vertices of $X\cap Y$
counted as paths of length zero. Following the paths gives a
bijection $\psi:Y\to X$. The union of a replacement $P':X\to Y$ with
these paths has all indegrees and outdegrees one, and its cycles
correspond to those of $\psi\circ P'$. So $P'$ completes the paths to
a tour exactly when $\psi\circ P'$ has one cycle.

For a fixed $x_0\in X$ consider the linear functional over $\F_2$
\[
   \varphi_\psi(f)=\sum_{\substack{A\subseteq X\\ x_0\in A}}
                      f(A,\psi^{-1}(A)).
\]
Since $P'(A)=\psi^{-1}(A)$ exactly when $(\psi\circ P')(A)=A$,
$\varphi_\psi(f_{P'})$ counts modulo two the invariant subsets of
$\psi\circ P'$ containing $x_0$. Each is a union of cycles that includes the cycle
through $x_0$. If there are $a$ cycles, the count is $2^{a-1}$,
which is odd exactly when $a=1$. In particular $\varphi_\psi(f_P)=1$.
If $P$ were discarded, its vector would be a sum of vectors of
earlier retained matchings. At least one of them would also have
value one under $\varphi_\psi$. The remaining paths use no edge with
tail in $X$, so adjoining them to this earlier matching gives a tour
preceding $T^\star$, a contradiction.

\paragraph{Which edges to include.}
Let $\mathcal P$ be the family of all retained matchings of size
$\ell_*$. Since $n/\ell_*\le q$,
\[
  |\mathcal P|\le\binom n{\ell_*}^{\!2}4^{\ell_*}
      \le (4\mathrm e^2 q^2)^{\ell_*} < D_{\max}^{\ell_*}.
\]
For each set $E_0$ contained in some member of $\mathcal P$, restrict
to the subfamily $\mathcal P(E_0)$ of matchings containing $E_0$.
Call $|\mathcal P(E_0\cup\{e\})|/|\mathcal P(E_0)|$ the frequency of an
edge $e$, and output the spanning graph $G(E_0)$ of the edges with
frequency at least $1/D_{\max}$. There are at most
$2^{\ell_*}|\mathcal P|<(2D_{\max})^{\ell_*}=(128q^2)^{\ceil{n/q}}$ sets
$E_0$, counting duplicates. The frequencies of the edges leaving a
vertex add up to at most one, as do those of the edges entering it,
and the frequencies of all edges add up to $\ell_*$. Therefore both degrees are at
most $D_{\max}$ and the number of edges is at most
$\ell_*D_{\max}\le128qn$.

To see why one of these graphs contains $T^\star$, start with
$E_0=\varnothing$. If $G(E_0)$ omits an edge $e$ of $T^\star$, then
\[
    |\mathcal P(E_0\cup\{e\})|
    < |\mathcal P(E_0)|/D_{\max}.
\]
Every edge of $E_0$ has frequency one, so $e\notin E_0$. Adjoin $e$
to $E_0$ and repeat. As long as $|E_0|\le\ell_*$, we can extend $E_0$
to an $\ell_*$-edge subset of $T^\star$, which lies in $\mathcal P$, so
the subfamily stays nonempty and $G(E_0)$ is listed. After $\ell_*$
additions the subfamily would have fewer than one matching. Hence we reach a listed
graph containing $T^\star$ sooner.

\paragraph{Running time.}
For $1\le t\le\ell_*$ there are $\binom nt^2$ pairs of vertex sets and
at most $t4^{t-1}$ candidates per pair. Sorting and elimination take
time polynomial in $4^t,n,B_{\rm int}$ per pair. We may scan $\mathcal P$ for
each of at most $2^{\ell_*}|\mathcal P|$ choices of $E_0$, counting
duplicates. Since $\ell_*\le n/2$, $\binom nt\le\binom n{\ell_*}\le
(\mathrm e q)^{\ell_*}$ and $\ell_*\le2n/q$, the total time is
$2^{O(n\log q/q)}(n+B_{\rm int})^{O(1)}$.
\end{proof}

\section{Feasibility queries}\label[appendix]{app:tour}

\subsection{The ETH counting algorithm for systems of tests}\label{app:counting}

A Boolean tensor network is a bipartite graph with a bit on each of its edges and a Boolean function at each of its vertices, which reads the incident bits in a prescribed order. Its contraction is the number of assignments of bits to the edges for which every vertex function returns one. Koana, Kumabe and Nederlof~\cite[Theorem~A.1]{kkn} state OpenAI's bound~\cite[Theorem~D.1, $\ell=1$]{oai} as follows.

\begin{theorem}[Contraction]\label{thm:contraction}
Fix a constant $C\ge1$. Let $s\ge2$ and $1\le P\le Cs$ be integers. Suppose the network has at most $Cs$ vertices and $Cs$ edges, and maximum degree at most $\ceil{s^{9/10}}$. Let $B_{\rm desc}$ be the total bit length of the network and the descriptions of the vertex functions. If a fixed deterministic algorithm evaluates each function on its incident bits in time polynomial in $s+B_{\rm desc}$, the contraction modulo $2^P$ can be computed deterministically in time $2^{O(s/\sqrt{\log s})}(s+B_{\rm desc})^{O(1)}$.
\end{theorem}

\begin{proof}[Proof of \cref{thm:counting} from \cref{thm:contraction}]
Koana, Kumabe and Nederlof~\cite[Appendix~A, proof of Theorem~2.2]{kkn} use the following reduction to decide feasibility, and it computes the exact count. First evaluate every test that reads no variables. If one rejects, the count is zero, and otherwise these tests are dropped. Give each variable that occurs in no test a unary test that always accepts. Create a network vertex for every test and join it to a separate vertex for each occurrence in that test. Connect the occurrence vertices of each variable in a path and subdivide each path edge once. Every occurrence and subdivision vertex requires all its incident bits to agree, and has degree at most three. The network is bipartite, with the occurrence vertices on one side and the tests and subdivision vertices on the other, and it has $O(s)$ vertices and edges. Each satisfying assignment of the system gives exactly one accepted assignment of the network, and conversely. With $v\le Cs$ variables the count is at most $2^v$, so taking $P=v+1$ in \cref{thm:contraction} recovers it exactly. Increasing $C$ and replacing $s$ by $2s$ satisfies the size and degree bounds.
\end{proof}

\subsection{Proof of \texorpdfstring{\cref{lem:query}}{Lemma 3.3}}\label{app:tourproof}

Let $H$ be the sparse graph, with vertices $1,\ldots,n$ and $m\ge n$ edges, and consider a query on $r$ tour variables. We write its conditions as a system of Boolean tests with $O(s_0)$ variables and occurrences and maximum arity $n^{3/4}(\log n)^{O(1)}$. Once each tour variable is fixed to a cycle cover and the vertex marks below are fixed, every other variable of the system is determined. Two applications of \cref{thm:counting} then give the exact number of tuples of tours that satisfy the query.

\paragraph{Cycle covers.}
For each tour variable $a$ and edge $e$ introduce a bit $x_{a,e}$ that indicates whether tour variable $a$ uses $e$. For each vertex and each tour variable, one test requires exactly one selected outgoing edge and another test exactly one selected incoming edge. These tests have arity at most $64q^2$ and use $2rm$ occurrences in total. The selected edges of each tour variable then form a cycle cover, that is, a permutation of the vertices.

\paragraph{Conditions (a), (b) and (d).}
Unary tests fix individual bits. For each prescription $\sum_a\alpha_ax_a=V$ in (b) and each edge $e$, one test reads the bits $x_{a,e}$ with $\alpha_a\ne0$ and checks that $\sum_a\alpha_ax_{a,e}=V_e$. Each tour variable has a nonzero coefficient in at most one prescription, so these tests use at most $rm$ occurrences and have arity at most $r$. For the aggregate $U$ of (d) and each edge $e$, one test reads the bits $x_{a,e}$ for $a\in S$ and $\gamma$ new bits, and checks that the new bits encode $U_e=\sum_{a\in S}x_{a,e}$ in binary with leading zeros. This is possible since $|S|\le p$, and these tests use at most $(r+\gamma)m$ occurrences. Unary tests fix prescribed digits of $U$, and by \cref{lem:hash} the hash condition on the $\lambda=m\gamma$ digits uses $O(\lambda)$ occurrences and arity $O(\sqrt{\lambda\log(\lambda+2)})$.

\paragraph{Condition (c).}
Split the edges into at most $\ceil{\sqrt m}$ groups of at most $\ceil{\sqrt m}$ edges each. For each group, one test reads the bits $x_{a,e}$ of its edges and $\ceil{\log Q}$ new bits, and checks that the new bits encode the least nonnegative residue modulo $Q$ of $\sum_e\omega_ex_{a,e}$ over the group. The residues of the coefficients $\omega_e$ are constants of the test. One final test reads all these residues, adds $z_0$, and checks that the result modulo $Q$ lies in $I$. Since $Q=(2^p+1)n+1\le2^{p+2}n$ and $p\le\log n$, each residue has $O(\log n)$ bits. These tests use $O(m+\sqrt m\log n)=O(m)$ occurrences, as $m\ge n$, and have arity $O(\sqrt m\log n)$.

\paragraph{Why disconnected covers cancel.}
We use the cycle expansion and sign computation of Hajiaghayi and
Mittal~\cite[v2, Lemmas~7.15 and~7.16]{hm}. Tulsyan~\cite[Theorems~5.3 and~5.5]{tulsyan} factors a related sign over blocks of vertices in a similar way. Consider one tour variable
with permutation $\pi$. Give each vertex $v$ a mark bit $\rho_v$,
with $\rho_1=0$. For an edge $e=(v,w)$ write $x_e$ for its selection
bit in this tour variable and introduce a bit $\tilde x_e$ for a marked selected edge.
One test on four bits enforces
\[
    x_e=1\ \Longrightarrow\ \rho_v=\rho_w,
    \qquad \tilde x_e=x_e \rho_v .
\]
Thus the set $Z$ of marked vertices is any union of cycles avoiding
vertex $1$. Assign the marking the sign $(-1)^{|Z|}\sgn(\pi|_Z)$, where $\pi|_Z$ is the restriction of $\pi$ to $Z$, a permutation of $Z$.
A marked cycle of length $d$ contributes $(-1)^d(-1)^{d-1}=-1$.
If $\nu$ cycles avoid vertex $1$, summing over the choices of which
of them to mark gives
\[
   \sum_Z(-1)^{|Z|}\sgn(\pi|_Z)=(1-1)^\nu
   =\begin{cases}
       1 & \text{if $\pi$ is a tour},\\
       0 & \text{otherwise}.
     \end{cases}
\]
In particular the empty marking has sign $+1$. The conditions (a)--(d)
read no marks, so for each fixed tuple of cycle covers we may sum
independently over the markings in each tour variable and multiply the sums.

\paragraph{Computing the sign with few occurrences.}
The sign of $\pi|_Z$ is determined by the parity of inversions
among marked edges. An inversion is a pair $(v,w),(v',w')$ with
$v<v'$ and $w>w'$. Partition the vertices in order into
$g=\ceil{n^{1/4}}$ consecutive blocks $K_1,\ldots,K_g$ whose
sizes differ by at most one. Store one bit $\chi_{ij}$ for the parity
of the number of marked edges from $K_i$ to $K_j$.

A test for each tail block $K_i$ reads the $\tilde x_e$ on all edges whose
tail lies in $K_i$, including edges internal to the block. It checks all $\chi_{ij}$ in its row and one bit $I_i$
for the parity of inversions with both tails in $K_i$. A test for
each head block $K_j$ reads the $\tilde x_e$ on all edges whose head lies in $K_j$, again including internal edges.
It checks one bit $J_j$ for the parity of inversions with both
heads in $K_j$ and tails in different blocks. All remaining
inversions have tails in blocks $i<i'$ and heads in blocks $j>j'$.
Conversely every pair of marked edges in these respective blocks
is an inversion, since the blocks are consecutive.

There is one marked edge leaving each marked vertex. Thus
$\sum_{i,j}\chi_{ij}$ gives $|Z|$ modulo two, and one test checks
the sign bit $\sigma$ of this tour variable by
\[
    \sigma\equiv
    \sum_{i,j} \chi_{ij}+\sum_i I_i+\sum_j J_j
    +\sum_{\substack{i<i'\\j>j'}}\chi_{ij}\chi_{i'j'}
    \pmod 2 .
\]
Each block test reads $O(n^{3/4}q^2+g)$ bits by the degree bound.
The sign test reads $g^2+2g+1$ bits. Each $\tilde x_e$ is read by just
one tail block and one head block in addition to the test defining
it. The marks and signs therefore use $O(r(m+n+g^2))=O(rm)$
occurrences in all.

\paragraph{Exact counting.}
Fix the parity of the $r$ sign bits first to zero and then to one, and count the satisfying assignments in both cases. Once the cycle covers and their vertex marks are fixed, all other bits are uniquely determined, including the group residues, the digits of $U$ and the intermediate values of the hash. By the cancellation above, subtracting the second count from the first gives exactly the number of ordered tuples of tours that satisfy the query. Different decompositions of a pool can contribute different tuples, and we only ask whether the difference is positive. A satisfying tuple can be recovered by fixing the bits $x_{a,e}$ one at a time with unary tests, keeping the difference positive, which takes $rm$ further queries.

The numbers of variables, tests and occurrences are all $O(s_0)$, where we used $\sqrt m\log n=O(m)$. Since $m\le128qn$ and $p,q,r$ are at most polylogarithmic in $n$, the maximum arity is at most $n^{3/4}(\log n)^{O(1)}$, which is below $\ceil{s_0^{9/10}}$ for sufficiently large $n$ because $s_0\ge m\ge n$. The descriptions of the tests and their evaluation times are polynomial in $n+B_{\rm int}$. Since $\log s_0=\Theta(\log n)$, the two applications of \cref{thm:counting} take time $2^{O(s_0/\sqrt{\log n})}(n+B_{\rm int})^{O(1)}$.\qed

\end{document}